\documentclass[12pt]{article}
\usepackage{amsmath, amssymb, amsthm}
\usepackage{graphicx}
\usepackage{enumerate}
\usepackage{natbib}
\usepackage{url} 
\usepackage[utf8]{inputenc}
\usepackage{multirow}
\usepackage{algorithm}
\usepackage{algorithmic}
\usepackage{float}
\usepackage{caption}
\usepackage{subcaption}
\usepackage{booktabs}
\usepackage{mathtools}
\usepackage{xcolor}
\usepackage{comment}

\def\spacingset#1{\renewcommand{\baselinestretch}%
{#1}\small\normalsize} \spacingset{1}

\newcommand{\ind}{\perp\!\!\!\!\perp} 
\def\E{\mathbb{E}}

\def\bsA{\boldsymbol{A}}
\def\bsC{\boldsymbol{C}}
\def\bsM{\boldsymbol{M}}
\def\bsX{\boldsymbol{X}}

\def\mN{\mathrm{N}}
\def\bfa{\boldsymbol{a}}

\def\bfm{\boldsymbol{m}}
\def\bfp{\boldsymbol{p}}
\def\bfq{\boldsymbol{q}}

\def\bfu{\boldsymbol{u}}
\def\bfv{\boldsymbol{v}}
\def\bfw{\boldsymbol{w}}
\def\bfz{\boldsymbol{z}}

\def\bfB{\mathbf{B}}

\def\bfI{\mathbf{I}}
\def\bfK{\mathbf{K}}
\def\bfQ{\mathbf{Q}}
\def\bfT{\mathbf{T}}

\def\bfV{\mathbf{V}}

\def\bfX{\mathbf{X}}

\def\bfzero{\mathbf{0}}

\def\bfbeta{\boldsymbol{\beta}}
\def\bfepsilon{\boldsymbol{\epsilon}}
\def\bfgamma{\boldsymbol{\gamma}}
\def\bfkappa{\boldsymbol{\kappa}}
\def\bflambda{\boldsymbol{\lambda}}
\def\bfnu{\boldsymbol{\nu}}

\def\bfpi{\boldsymbol{\pi}}

\def\bfrho{\boldsymbol{\rho}}
\def\bftheta{\boldsymbol{\theta}}

\def\bfDelta{\boldsymbol{\Delta}}
\def\bfLambda{\boldsymbol{\Lambda}}
\def\bfLambdap{(\bfLambda^\top\bfLambda)^{-1}\bfLambda^\top}
\def\bfOmega{\boldsymbol{\Omega}}

\begin{document}

\title{\bf Bayesian Mediation Analysis for Integrative Microbiome -- Metabolome Networks with Latent Mediators and Uncertain Metabolite Annotation}

\author{Guoxuan Ma$^1$, 
Jasmine Chong$^2$,
Elizabeth Aiken$^2$, 
Gen Li$^1$, \\
Shuzhao Li$^{2}\footnote{Corresponding authors. Emails: Shuzhao.Li@jax.org and jiankang@umich.edu}$,
Jian Kang$^{1*}$\\
$^1$Department of Biostatistics, University of Michigan \\
$^2$The Jackson Laboratory}

\maketitle

\bigskip
\begin{abstract}
Integrative microbiome-metabolome studies offer an opportunity to investigate how microbial activity influences host phenotypes through metabolic mechanisms, which informs the design of targeted intervention strategies. Causal mediation analysis provides a natural framework for this goal but faces several methodological challenges, including high-dimensional multiple exposures and mediators, latent mediators observed only indirectly through untargeted metabolomics, uncertainty in metabolite annotation, and complex biological network structure. We propose a Bayesian framework for causal mediation analysis that jointly addresses these challenges by incorporating prior biological knowledge through a three-layer microbiome-metabolome network. The proposed approach formulates mediation analysis in terms of latent metabolites and derives a practical working model based on observed metabolic features with a feature-metabolite annotation model. Simulation studies show substantially improved estimation accuracy for natural indirect effects compared with existing mediation approaches, particularly in high-dimensional settings. Application to a longitudinal mouse microbiome-metabolome study decomposes effect of microbial gene groups and identifies metabolite-mediated pathways linking microbial functional genes to obesity, which offers biologically interpretable insights with implications for intervention design.
\end{abstract}

\vfill

\spacingset{1.5}

\section{Introduction}
\label{sec:intro}

The human gut microbiome, defined as the collective genetic materials of microbes inhabiting the gastrointestinal tract, constitutes a highly complex biological ecosystem that carries out essential functions for host physiology and health \citep{chong2017computational, zierer2018fecal}. These microbial communities communicate through metabolites and pathways that are evolutionarily conserved, thereby influencing host biological processes across multiple systems \citep{chong2017computational}. There is a growing evidence underscoring the central role of the gut microbiome-metabolome axis in human health and diseases, such as obesity and insulin resistance \citep{turnbaugh2009core, pedersen2016human}. In this context, metabolomics, which profiles the qualitative and quantitative states of small molecules (such as amino acids, lipids, and organic acids), serves as a crucial bridge linking host phenotypes with microbial activities. In particular, the fecal metabolome has been regarded as a direct downstream readout of metabolic functions of upstream gut microbiome and as an intermediate phenotype connecting microbiome compositions with host physiology \citep{zierer2018fecal}. This close interplay between the gut microbiome and fecal metabolome, together with their significance in human diseases, motivate the development of statistical methodologies that can jointly model these high-dimensional data modalities to reveal causal pathways from microbial activities to health outcomes, mediated through metabolites. Such methodological advances can help decide which mode of intervention, targeting the gut microbiome or targeting host metabolism, is more effective for improving a given health outcome, thereby informing the design of future interventions.

\begin{figure}[t]
    \spacingset{1}
    \centering
    \includegraphics[width=0.8\linewidth]{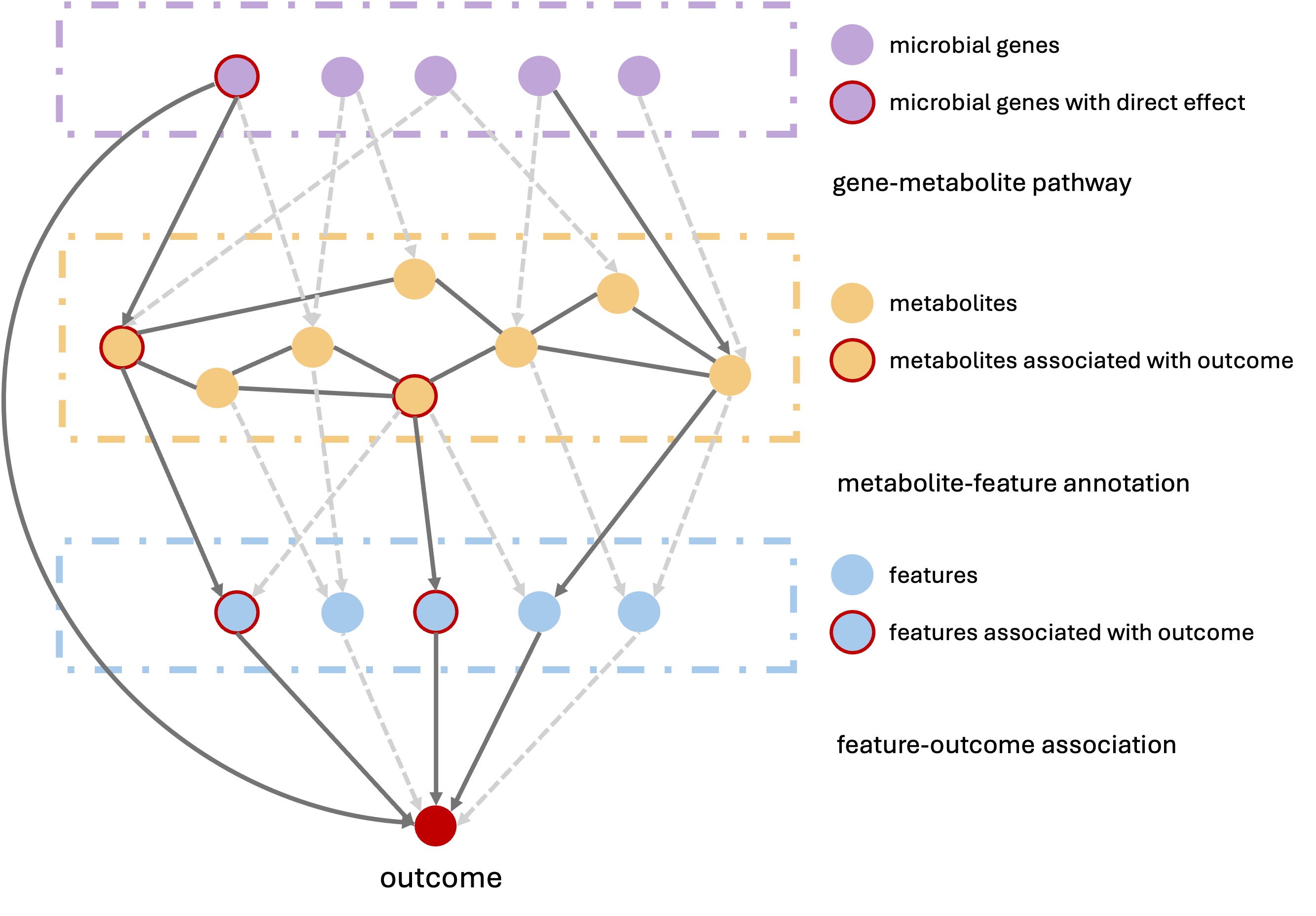}
    \caption{Conceptual framework of the three-layer microbiome-metabolome network. The schematic illustrates the hierarchical mapping from microbial genes (exposures) through a latent metabolic network (mediators) to observed LC-MS features (proxies) and their collective association with a biological outcome. Line with arrows denote direct effects and enzymatic/biochemical pathways. Dashed line represent potential pathways, while solid lines denote identified pathways or associations.}
    \label{fig:data}
\end{figure}

The gut microbiome-fecal metabolome data encompasses both subject-level measurements and networks derived from prior knowledge, both of which must be incorporated into statistical modeling. At the subject level, high-dimensional microbial gene abundances are measured, while fecal metabolic feature intensities are obtained through untargeted metabolomics using liquid chromatography-mass spectrometry (LC-MS). Unlike targeted metabolomics, untargeted LC-MS features do not correspond directly to chemically identified metabolites. Instead, feature-to-metabolite matches are inferred based on mass-to-charge ratio (m/z) and retention time, often yielding multiple candidate metabolites for a single feature and vice versa \citep{uppal2017xmsannotator, ma2024bayesian}. This inherent ambiguity, referred to as uncertainty in metabolite annotation, can be represented as a bipartite network between features and metabolites, where metabolites are treated as latent variables and features are proxy observations \citep{ma2024bayesian}. Beyond measurement-level complexity, additional network structures capture biological prior knowledge. Specifically, microbial gene-metabolite connections are derived from known enzymatic reactions, where microbial genes encode enzymes that catalyze metabolic reactions. Likewise, metabolite-metabolite networks arise from biochemical reaction pathways, with links defined by the co-occurrence of metabolites within the same reaction. Therefore, the gut microbiome-fecal metabolome data can be viewed as a three-layer (microbial gene $\rightarrow$ metabolite $\rightarrow$ feature) network. The first layer connects microbial genes to their corresponding metabolites, based on known metabolic reactions; the second layer is a latent metabolic network; the third layer accounts for the uncertain annotation between underlying (latent) metabolites and observed features acquired from the LC-MS-based metabolomics. All three networks are observable or can be derived from biological knowledge. This complex data structure, which involves high-dimensional exposures and latent mediators on network, calls for an advancement in mediation analysis on a multimodal partially observed network.

Mediation analysis has long been used to investigate how an exposure influences an outcome through an intermediate variable, formalized in psychology by \citet{baron1986moderator} and later rigorously developed within the potential outcomes framework by \citet{albert2008mediation}. Classical approaches provide clear identification conditions and estimation strategies for single-exposure, single-mediator settings. Extensions to multiple mediators (single exposure) have been proposed, for example by \citet{vanderweele2014mediation}, and have been further adapted to high-dimensional biomedical data, such as imaging, epigenetic, and omics studies, using regularization or Bayesian shrinkage to stabilize estimation \citep{song2020bayesian, xu2024bayesian}. By contrast, multiple-exposure (single mediator) settings have received comparatively less attention; for instance, \citet{wang2019bayesian} developed a Bayesian hierarchical model with Laplace priors to estimate causal mediation effects. Limited work has focused on multiple exposures, multiple mediators settings. \citet{zhao2024mediation} assumed there exist orthogonal components that demonstrate parallel mediation mechanisms on the outcome under the linear structural equation modeling framework. All these methods assume fully observed data. While recent advances have extended mediation analysis to accommodate latent variables \citep{derkach2019high, miovcevic2019tutorial}, such approaches typically disregard biological network structure and remain unsuitable for the complex multilayer microbiome-metabolome network with multiple exposures and multiple latent mediators. 

In microbiome research, mediation analysis has been primarily applied to study how microbial communities act as mediators between exposures and health outcomes. For example, sparse compositional mediation models have been developed to account for the compositional nature of microbiome data \citep{sohn2022compositional}, while \citet{kartiosuo2024hypothesis} considered compositional causal mediation when a priori knowledge is available about the hierarchy for a restricted number of microbiome taxa as mediators. Alternative approaches include distance-based method for testing the mediation effect of the human microbiome \citep{zhang2018distance} and closed testing-based selection procedure with desirable confidence to select significant mediators \citep{zhang2021mediation}. However, these methods assume a single exposure with multiple microbial mediators. \citet{liang2024relationships} considered multiple exposures and multiple mediators but relied on pairwise mediation analysis between microbiome features and brain network node properties, which limits its ability to capture joint and network-mediated effects. In studies that integrate both microbiome and metabolome, mediation analysis has been applied primarily through relatively simple frameworks, such as pairwise mediation analysis or direct use of structural equation modeling, and ignore the challenges in feature-metabolite annotation \citep{kan2025causal}. Therefore, existing applications remain limited in methodological development and are not well suited for uncovering the casual mediation pathways in microbiome-metabolome network.

In this paper, we propose a framework of Bayesian Mediation Analysis on Integrative Microbiome – Metabolome Networks (BMAIMN) for natural indirect effect (NIE) estimation, which addresses challenges in high-dimensional mediation settings with multiple exposures and latent mediators across a three-layer network. We start from an underlying model including (1) an outcome regression on metabolic features (observed proxies for mediators) and microbial genes (exposures) and (2) a regression of metabolite abundances (mediators) on microbial genes (exposures), which yields NIE estimations of microbial genes through metabolites if metabolite measurements were observable. Then, we develop a working model for practical NIE estimation based on an annotation-based feature generation model to connect latent metabolites to observed features. To incorporate network information, we design a sparse hierarchical network-based priors, which  builds upon our previous work \citep{ma2024bayesian} addressing uncertainty in feature-metabolite annotation but does not account for upstream microbiome information nor subject-level observations. For posterior computation, we develop a blocked Gibbs sampler and exploits conjugacy for computational efficiency.

\section{Method}\label{sec:method}

\subsection{Definitions, notations and assumptions}\label{sec:method_definition}

In this study, we consider causal mediation analysis in settings with multiple exposures and multiple latent mediators. The mediators are not directly observed; instead, we observe their proxies that require proper annotation to establish their correspondence with the underlying mediators. In the gut microbiome-fecal metabolome network, gut microbial gene abundances serve as exposures, fecal metabolites represent latent mediators, and LC-MS metabolic features are their observable proxies. Since our model development is highly motivated by the microbiome-metabolome network integration application, we will use causal inference terms and their counterparts in application interchangeably, i.e., exposures/microbial genes, metabolites/mediators, and features/mediator proxies. Suppose there are $n$ subjects and for subject $i=1,\ldots,n$, we collect data on $p_a$ exposures $\bsA_i\in\mathbb{R}^{p_a}$ (microbial genes abundance), $p_x$ mediator proxies $\bsX_i\in\mathbb{R}^{p_x}$ (metabolic features), $p_c$ covariates $\bsC_i\in\mathbb{R}^{p_c}$, and a scalar outcome $Y_i\in\mathbb{R}$. Let $\bsM_i\in\mathbb{R}^{p_m}$ denote $p_m$ latent mediators (metabolites abundance) for subject $i$. We focus on the case where all variables are continuous. We first develop the framework based on latent mediators as if they were observable, and then establish a working model based on their observed proxies for estimation in practice.  

We adopt the potential outcomes framework to formally define mediators and their causal effects. In particular, this study focuses on the natural indirect effect (NIE), which captures the effect mediated through the whole set of mediators. For subject $i$, let $\bsM_i(\bfa)$ denote the counterfactual values of the $p_m$ mediators if the $p_a$ exposures were $\bfa$, and $Y_i(\bfa, \bfm)$ denote the counterfactual outcome if exposures were $\bfa$ and mediators were $\bfm$. Then, the NIE is defined by $Y_i(\bfa, \bsM_i(\bfa))-Y_i(\bfa, \bsM_i(\bfa^*))$, which is the change in the potential outcome when mediators change from $\bsM_i(\bfa^*)$  to $\bsM_i(\bfa)$ while exposures are fixed at $\bfa$. 

Since counterfactual variables are hypothetical and cannot be fully observed in real data, we make the Stable Unit Treatment Value Assumption (SUTVA) to connect them to observed data. Under SUTVA, the observed variables are the same as the counterfactual variables corresponding to the actually observed exposures, i.e., $\bsM_i=\bsM_i(\bsA_i)$ and $Y_i=Y_i(\bsA_i, \bsM_i)$. While NIE is defined using counterfactual variables, the average NIE can be identified based on observed data under additional assumptions \citep{vanderweele2014mediation}. We use $X \ind Y \mid Z$ to denote $X$ is independent of $Y$ conditional on $Z$. Theses assumptions are: (1) there is no unmeasured outcome-exposures confounding, i.e., $Y_i(\bfa,\bfm) \ind \bsA_i \mid \bsC_i$; (2) there is no unmeasured mediators-exposures confounding, i.e., $\bsM_i(\bfa) \ind \bsA_i \mid \bsC_i$; (3) there is no unmeasured outcome-mediators confounding after controlling exposures, i.e., $Y_i(\bfa,\bfm) \ind \bsM_i \mid \{\bsC_i, \bsA_i\}$; (4) there is no downstream effect of exposures that confound the mediator-outcome relationship for any of the mediators, i.e., $Y_i(\bfa,\bfm) \ind \bsM_i(\bfa^*) \mid \bsC_i$. Finally, the temporal ordering assumption also needs to be satisfied, which is typically made in all mediation analysis; that is, the exposures precede the mediators, which precede the outcome. With the above assumptions, the average NIE can be identified by
$\text{NIE}(\bfa, \bfa^*) = \E\big[Y_i(\bfa, \bsM_i(\bfa))-Y_i(\bfa, \bsM_i(\bfa^*)) \mid \bsC_i\big] = \int_{\bfm} \E[Y_i \mid \bfa, \bfm, \bsC_i] \big\{\Pr(\bsM_i = \bfm \mid \bfa, \bsC_i) - \Pr(\bsM_i = \bfm \mid \bfa^*, \bsC_i) \big\} d\bfm$, and estimated by modeling $\E[Y_i \mid \bsA_i, \bsM_i, \bsC_i]$ and $\E[\bsM_i \mid \bsA_i, \bsC_i]$ based on observed data. 

The data include three networks. The first network, represented by a $p_a\times p_m$ binary matrix $\bfDelta$, encodes the microbial gene-metabolite connections, which are derived from known enzymatic reactions. The entry $\delta_{i_a, i_m}$ is 1 if microbial gene $i_a$ encodes enzymes that catalyze a reaction where metabolite $i_m$ is a participant, and $\delta_{i_a, i_m}$ is 0 otherwise. The second network is a network between metabolites where a link exists between two metabolites if they participate in the same reaction. Let $\bfOmega$ denote the binary adjacency matrix for the metabolic network. The third network encodes the feature-metabolite pre-annotation confidence, denoted by a $p_x\times p_m$ matrix $\bfQ$. The entry $q_{i_x, i_m}\in [0, 1]$ represents the prior confidence of annotating feature $i_x$ to metabolite $i_m$, which can be calculated based on the multiple matching status and other characteristics of each feature \citep{uppal2017xmsannotator}. Let $\bfq_{i_x} = (q_{i_x, 1}, \ldots,q_{i_x, p_m})^\top$ be row $i_x$ of $\bfQ$ and $\sum_{i_m=1}^{p_m} q_{i_x, i_m}=1$ for all $i_x$ since we assume only one metabolite can be the true annotation of a feature. 

\subsection{Model}\label{sec:method_model}

The average NIE identification is based on models for $\E[Y_i \mid \bsA_i, \bsM_i, \bsC_i]$ and $\E[\bsM_i \mid \bsA_i, \bsC_i]$, given that mediators were observable. However, in the microbiome-metabolome application, metabolites serve as mediators and are not directly observable; we instead measure metabolic features as their proxies. Therefore, we first present an underlying model for NIE estimation assuming metabolite measurements are available, and then establish a working model for practical estimation based on features using feature-metabolite annotations. 

\subsubsection{Underlying model}\label{sec:method_model_underlying}

For subject $i=1,\ldots,n$, we assume the continuous outcome of interest $Y_i$ is associated with $p_a$ exposures $\bsA_i$, $p_m$ mediators $\bsM_i$, and $p_c$ covariates $\bsC_i$ with the first element being 1 for intercept,
\begin{align}
    Y_i = \bsM_i^\top\bfbeta_m + \bsA_i^\top\bfbeta_a + \bsC_i^\top\bfbeta_c + \epsilon_{y,i}, \label{eq:c4_outcome_regression_underlying}
\end{align}
where $\bfbeta_m\in\mathbb{R}^{p_m}$, $\bfbeta_a\in\mathbb{R}^{p_a}$, and $\bfbeta_c\in\mathbb{R}^{p_c}$ are regression coefficients, and $\epsilon_{y, i}$ is i.i.d. error with mean 0. Then, we assume the mediators $\bsM_i$ is associated with exposures $\bsA_i$ and covariates $\bsC_i$,
\begin{align}
    \bsM_i = \bfB_a\bsA_i + \bfB_c\bsC_i + \bfepsilon_{m,i}, \label{eq:c4_mediator_regression_underlying}
\end{align}
where $\bfB_a\in\mathbb{R}^{p_m \times p_a}$ and $\bfB_c\in\mathbb{R}^{p_m \times p_c}$ are regression coefficients, and $\bfepsilon_{m,i}$ is i.i.d. error with mean $\bfzero$. With (\ref{eq:c4_outcome_regression_underlying}) and (\ref{eq:c4_mediator_regression_underlying}), the average (aggregated) NIE in can be obtained by,
\begin{align}
    \text{NIE}(\bfa, \bfa^*) = (\bfa - \bfa^*)\bfB_a^\top\bfbeta_m. \label{eq:c4_agg_NIE_underlying}
\end{align}
In particular, the average decomposed NIE on the pathway from exposure $i_a$ to the outcome, mediated through metabolite $i_m$ is identified by,
\begin{align}
    \text{NIE}_{i_a \rightarrow i_m}(a_{i_a}, a^*_{i_a}) = (a_{i_a} - a^*_{i_a})b_{a,i_a, i_m}\beta_{m,i_m}, \label{eq:c4_decomp_NIE_underlying}
\end{align}
where we set $\bfa=\bfa^*$ expect for their $i_a$-th components (which take $a_{i_a}$ and $a^*_{i_a}$ respectively), and $b_{a,i_a, i_m}$ represents $(i_a, i_m)$ entry of $\bfB_a^\top$ and $\beta_{m,i_m}$ the $i_m$-th element of $\bfbeta_m$. 

\subsubsection{Annotation-based feature generation model}

To connect latent mediators (metabolites) to their proxy observations (features), we employ a feature-metabolite annotation model. Specifically, for each subject $i$, we assume feature abundances $\bsX_i$ arise from metabolite abundances $\bsM_i$,
\begin{align}
    \bsX_i = \bfLambda\bsM_i + \bfepsilon_{x,i}, \label{eq:c4_annotation}
\end{align}
where $\bfLambda$ is a $p_x\times p_m$ annotation matrix between features and metabolites and $\bfepsilon_{x,i}$ is i.i.d. error with mean $\bfzero$. The annotation can be specified as either soft (entries of $\bfLambda$ between 0 and 1) or hard (binary entries). In untargeted metabolomics, observed LC–MS features are characterized by mass-to-charge ratio and retention time, which correspond to signals originating from metabolites \citep{schrimpe2016untargeted}; feature intensities are approximately additive combinations of signals from metabolites, so a linear source model provides a natural and interpretable way to relating metabolites to features. 

\subsubsection{Working model}\label{sec:method_model_working}

The NIE in Section \ref{sec:method_model_underlying} are identified in terms of latent mediators, which are unobservable in practice. We connect these latent mediators to their observable proxies by the annotation model (\ref{eq:c4_annotation}). Specifically, the feature-metabolite annotation model (\ref{eq:c4_annotation}) implies $\bsM_i = \widehat{\bsM}_i - \bfepsilon'_{x, i}$, where $\widehat{\bsM}_i=\bfLambdap\bfX_i$ and $\bfepsilon'_{m, i}=\bfLambdap\bfepsilon_{x, i}$. Substituting $\bsM_i$ by $\widehat{\bsM}_i - \bfepsilon'_{m, i}$ in (\ref{eq:c4_outcome_regression_underlying}), $\bsM_i$ by $\bfB_a\bsA_i + \bfB_c\bsC_i + \bfepsilon_{m,i}$ according to (\ref{eq:c4_mediator_regression_underlying}) in (\ref{eq:c4_annotation}), and rearranging terms, we have the following working model,
\begin{align}
    Y_i &= \bsX_i^\top\tilde{\bfbeta}_x + \bsA_i^\top\bfbeta_a + \bsC_i^\top\bfbeta_c + \tilde{\epsilon}_{y,i}, \label{eq:c4_outcome_regression_working}\\
    \bsX_i &= \tilde{\bfB}_a\bsA_i + \tilde{\bfB}_c\bsC_i + \tilde{\bfepsilon}_{x,i}, \label{eq:c4_mediator_regression_working}
\end{align}
where $\tilde{\bfbeta}_x=\bfLambda(\bfLambda^\top\bfLambda)^{-1}\bfbeta_m$, $\tilde{\bfB}_a=\bfLambda\bfB_a$, $\tilde{\bfB}_c=\bfLambda\bfB_c$, $\tilde{\epsilon}_{y,i}=\epsilon_{y,i} - \bfepsilon_{x, i}\bfLambda(\bfLambda^\top\bfLambda)^{-1}\bfbeta_m$ and $\tilde{\bfepsilon}_{x,i}=\bfLambda\bfepsilon_{m, i}$. Then, the average NIE in (\ref{eq:c4_agg_NIE_underlying}) and (\ref{eq:c4_decomp_NIE_underlying}) can be identified by using $\bfB_a = (\bfLambda^\top\bfLambda)^{-1}\bfLambda^\top\tilde{\bfB}_a$ and $\bfbeta_m = \bfLambda^\top\tilde{\bfbeta}_x$, which can be estimated based on observed data. 

\paragraph{Remark 1} We note that $\mathbb{E}[\tilde\epsilon_{y,i}\mid\bsX_i,\bsA_i,\bsC_i]$ is not exactly zero, since both $\tilde\epsilon_{y,i}$ and $\bsX_i$ contain $\bfepsilon_{x,i}$. This induces a bias in the NIE estimator due to measurement error, which is small when technical variability is small relative to biological variability. Simulations show that this conditional expectation is close to zero and the relative bias of the NIE is small. Moreover, each pathway-specific effect is attenuated toward zero, so pathway-specific NIE estimates are conservative. The proposed model therefore remains reliable for NIE estimation and pathway identification in practice.

\paragraph{Remark 2} As a desired property, the aggregated NIE from exposures through mediator proxies equals to the aggregated NIE from exposures through latent mediators, NIE through mediator proxies $=\tilde{\bfB}_a^\top\tilde{\bfbeta}_x=\bfB_a^\top\bfLambda^\top\bfLambda(\bfLambda^\top\bfLambda)^{-1}\bfbeta_m=\bfB_a^\top\bfbeta_m =$ NIE through mediators.

\subsection{Network-based priors}

In this section, we specify network-based priors to incorporate the three-layer microbiome-metabolome network information, including the feature-metabolite annotation layer, the metabolic network layer, and the metabolite-microbial gene connection layer.

\subsubsection{Sparse Bayesian factor model for feature-metabolite annotation}

Without loss of generality, let $\tilde{\bfbeta}_{x, i_x} = \phi_{i_x} r_{i_x}$, where $r_{i_x}>0$ is the feature effect and $\phi_{i_x}\in\{-1,0,1\}$ for $i_x=1,\ldots,p_x$ is the direction of the effect. Based on our previous work \citep{ma2024bayesian}, we adopt a sparse Bayesian factor model with one-hot constraints to model the feature-metabolite annotation, which connects observable features to latent metabolites, 
$r_{i_x} = \sum_{i_m=1}^{p_m} \lambda_{i_x, i_m}\eta^{*}_{i_m} + \epsilon_{i_m}$ with $\epsilon_{i_m}\overset{i.i.d.}{\sim}\text{N}(0, \sigma^{2})$,
for $i_x=1, \ldots, p_x$, where $\eta^{*}_{i_m}$ is the latent effect from metabolite $i_m$ and $\lambda_{i_x, i_m}$ is the binary indicator of annotating feature $i_m$ to metabolite $i_m$, with $\lambda_{i_x, i_m} = 1$ denoting an annotation and $\lambda_{i_x, i_m} = 0$ otherwise. The likelihood for $r_{i_x}$ is $(r_{i_x} \; | \; \eta^{*}_{i_m}, \sigma^{2}) \sim \mN^+(\eta^{*}_{i_m}, \sigma^{2})$ for $i_m$ such that feature $i_x$ is annotated to metabolite $i_m$. We assume only one metabolite can be the true annotation of a feature, for all $i_x$, we require $\bflambda_{i_x} = (\lambda_{i_x, 1}, \ldots, \lambda_{i_x, p_m})^\top$ to be a one-hot binary vector, that is, $\lambda_{i_x, i_m}=1$ if and only if $\lambda_{i_x, i'_m}=0$ for $i'_m \neq i_m$. Then, with the pre-annotation confidence, $\bfq_{i_x}$, the prior of $\bflambda_{i_x}$ is $\text{Multinomial}(1, \bfq_{i_x})$, where $\lambda_{i_x,i_m} = 0$ if $q_{i_x,i_m} = 0$ while $\lambda_{i_x, i_m}$ may take either 0 or 1 if $q_{i_x, i_m} > 0$, for all $i_x=1,\ldots,p_x$.

\subsubsection{Two-component mixture model for latent metabolite effects}

We model the latent metabolite effect $\eta^{*}_{i_m}$ by a mixture distribution of a null component and a alternative component, i.e.,
$\eta^{*}_{i_m}\sim\pi_0 g_0(\eta^{*}_{i_m}) + \pi_1 g_1(\eta^{*}_{i_m})$,
where $\pi_0$ and $\pi_1$ are the proportions of metabolites that are clinically irrelevant and clinically relevant, respectively; functions $g_0$ and $g_1$ represent the densities for the two components. The null component density $g_0$ contributes to the null distribution of feature effects centered at 0, which we model by a centered Gaussian, i.e., $g_0\sim\text{N}(0, \gamma_0)$. To allow more flexibility of the alternative component, we utilize a Dirichlet process mixture (DPM), i.e., $g_1\sim\mathcal{DP}(P_0, \tau)$, where $\gamma_0$ is the null component variance, $P_0$ is the base measure of a Dirichlet Process defined on $\mathcal{R}\times[0, \infty)$ and $\tau$ is the precision parameter. Equivalently, we can represent this mixture model by
\begin{align}
    \eta^{*}_{i_m} = \eta_{0}^{1-z_{i_m}}\eta_{i_m}^{z_{i_m}}, \quad \eta_0 \; | \; \gamma_0 \; \sim \; \text{N}(0, \gamma_0), \quad \eta_{i_m} \; \sim \; \mathcal{DP}(P_0, \tau) \label{eq:c4_equvalent_mixture}
\end{align}
where $\eta_{i_m}$ is the latent effect for clinically relevant metabolite $i_m$, $\eta_0$ is the latent effect for all clinically irrelevant metabolites, and $z_{i_m}$ is the binary latent class label for metabolite $i_m$. The latent metabolite score $\eta^{*}_{i_m} = \eta_{i_m}$ if metabolite $i_m$ is clinically relevant ($z_{i_m} = 1$, the alternative component) and $\eta^{*}_{i_m} = \eta_0$ if metabolite $i_m$ is clinically irrelevant ($z_{i_m} = 0$, the null component). 

\subsubsection{Weighted Potts prior for on-network metabolite class labels}

To incorporate the topological structure of the metabolic network, we assign a weighted Potts prior \citep{jin2022feature} to latent metabolite class labels $\bfz=(z_1,\ldots,z_{p_m})^\top$, with the following probability mass function up to a scaling factor,
\begin{align}
    \pi(\bfz\;|\;\bfpi, \bfrho, \bfw, \bfOmega) \propto \exp\Bigg\{\sum_{i_m=1}^{p_m}\Big[\Tilde{w}_{i_m}\log\{(1-\pi_{i_m})^{1-z_{i_m}}\pi_{i_m}^{z_{i_m}}\}+\rho_{z_{i_m}}\sum_{i'_m\ne i_m}^{p_m} w_{i'_m} \omega_{i'_m,i_m} \text{I}_{\{z_{i'_m}=z_{i_m}\}}\Big]\Bigg\} \nonumber
\end{align}
where $\text{I}_A$ is the indicator function of event $A$, $\bfpi = (\pi_1, \ldots, \pi_{p_m})^\top$, $\bfrho = (\rho_0, \rho_1)^\top$ with $\rho_0, \rho_1 \ge 0$, $\bfw = (w_1, \ldots, w_{p_m})^\top$ with $w_{i_m} \ge 0$, and $\bfOmega = (\omega_{i_m, i'_m})$ is the metabolic network adjacency matrix. The parameter $\bfpi$ represents the prior probability of the metabolite being clinically relevant. The parameter $\bfrho$ controls the global strength of the neighbourhood similarity of $\bfz$, while weights $\bfw$ controls the local similarity level. The neighborhood weight $\Tilde{w}_{i_m}=\sum_{i'_m=1}^{p_m} \omega_{i'_m, i_m}w_{i'_m} / \sum_{i'_m=1}^{p_m} c_{i'_m, i_m}$ represents the average neighborhood weight for metabolite $i_m$. From this point, we assume that the local similarity is the same and take $w_{i_m}=1$ for $i_m=1,\ldots,p_m$ for simplicity.

\subsubsection{Conditional logit model for metabolite importance probability}

We consider a conditional logit model for the probability $\bfpi$ of a metabolite being important based on the upstream enzyme-specific summary statistics and the metabolite-enzyme matching, $\text{logit}(\pi_{i_m}) = \theta_0 + \sum_{i_a=1}^{p_a} \theta_l\delta_{i_a,i_m}\beta_{a,i_a}$ and $\bftheta \mid \sigma^2_\theta \sim \mN(\bfzero_{p_a+1}, \sigma^2_\theta\bfI_{p_a+1})$, where $\bftheta=(\theta_0, \ldots, \theta_m)^\top$ is the regression coefficient for the effect of microbial genes, $\bfzero_{d}$ is an all-zero vector of length $d$, and $\bfI_{d}$ is a $d\times d$ identity matrix. The effect of microbial genes, $\beta_{a, i_a}$ for $i_a=1,\ldots,p_a$, follow a mixture distribution where it has a point mass at 0 and a normal density otherwise, i.e., $\beta_{a, i_a}\sim u_{i_a}\mathbb{I}_{\{0\}}+(1-u_{i_a})\times\mN(0, \sigma^2_{\beta_a})\nonumber$, where $\mathbb{I}_{\{0\}}$ represents a probability measure that places all mass at 0 and $u_{i_a} = \Pr(\beta_{a,i_a}=0)$. 

\section{Posterior Inference}\label{sec:posterior}
\subsection{Equivalent model representation}\label{sec:equivenlent_representation}
\subsubsection{Stick-breaking prior for latent metabolite scores}
For efficient posterior computation, we construct an equivalent model representation of the alternative component in (\ref{eq:c4_equvalent_mixture}), i.e., $\eta_{i_m} \; \sim \; \mathcal{DP}(P_0, \tau)$, by following \citep{neal2000markov} that DPM models can be obtained by taking the limit as the number of clusters goes to infinity. We employ the stick-breaking prior to approximate the Dirichlet Process \citep{ishwaran2001gibbs}. Let $G$ denote the number of clusters, and $\bfK=(K_1,\ldots,K_{p_m})^\top$ denote the cluster labels for metabolites. Let Categorical$(\bfp)$ denote the categorical distribution with probability parameter $\bfp$. Denote $\bfm=(m_1,\ldots,m_G)^\top$ and $\bfgamma=(\gamma_1,\ldots,\gamma_G)^\top$ as the cluster means and variances, respectively. Then, as $G\rightarrow\infty$, (\ref{eq:c4_equvalent_mixture}) is equivalent to the following, for $i_m=1,\dots,p_m$, 
\begin{align*}
    \eta_{i_m} \; | \; \bfm, \bfgamma, \bfK\sim\text{N}\left(\sum_{g=1}^G \text{I}_{\{K_{i_m} = g\}}m_{g}, \sum_{g=1}^G \text{I}_{\{K_{i_m} = g\}}\gamma_{g}\right), \quad
    K_{i_m} \; | \; \bfp\sim\text{Categorical}(\bfp), 
\end{align*}
where $\bfp\sim\pi(\bfu, \bfv)$ is the stick-breaking prior parameterized by $\bfu$ and $\bfv$. 

\subsubsection{P\'olya-Gamma data augmentation for the conditional logit model}

We introduce latent variables $\bfnu=(\nu_1,\ldots,\nu_{p_m})^\top$ for posterior sampling of $\bftheta_{0:p_m}$. For $i_m=1,\ldots,p_m$, let $\nu_{i_m}$ denote a P\'olya-Gamma variable, i.e., $\nu_{i_m}\sim\text{PG}(1, 0)$. Then, using Theorem 1 from \citep{polson2013bayesian}, the conditional prior density of $\bfz$, given $\bfnu$, $\bftheta$ and $\bfbeta_a$, is conjugate to the Gaussian prior of $\bftheta$. Let $t_{i_a,i_m}=\delta_{i_a, i_m}\beta_{a,i_m}$ and $\bfT=(t_{i_a,i_m})$. Then, the conditional prior density of $\bfz$ is
\begin{align}
    \pi(\bfz\mid\bfnu,\bftheta,\bfrho,\bfOmega,\bfT) \propto \exp\left\{\bfkappa^\top\bfT\bftheta - \frac{1}{2}\bftheta^\top\bfT^\top\bfV\bfT\bftheta\right\}\times\exp\left\{\sum_{{i_m}=1}^{p_m}\rho_{z_{i_m}}\sum_{i'_m\ne i_m}^{p_m} \omega_{i'_m,i_m} \text{I}_{\{z_{i'_m}=z_{i_m}\}}\Big]\right\}, \nonumber
\end{align}
where $\bfkappa=(z_1-1/2,\ldots,z_{p_m}-1/2)^\top$ and $\bfV=\text{diag}\{\nu_1,\ldots,\nu_{p_m}\}$. The full conditional of $\bftheta$ follows standard calculation as the second term above is a constant regarding $\bftheta$. For $i_m=1,\ldots,p_m$, the full conditional of $\nu_{i_m}$ is also P\'olya-Gamma with parameters 1 and $\text{logit}(\pi_{i_m})$, i.e., $\nu_{i_m}\mid\pi_{i_m}\sim\text{PG}(1, \theta_0 + \sum_{i_a=1}^{p_a} \theta_{i_a}\delta_{i_a,i_m}\beta_{a, i_a})$.

\subsection{Posterior sampling and natural indirect effect estimation}

We adopt a two-stage posterior inference framework for efficient sampling and stable model performance. In the first stage, we develop a blocked Gibbs sampler for posterior inferences of the hierarchical model of (\ref{eq:c4_outcome_regression_working}). We rely on an equivalent model representation described in Section \ref{sec:equivenlent_representation} for DPM and the logit model and utilize a blocked Gibbs sampling algorithm for efficient posterior sampling. We obtain posterior samples of the latent metabolite class labels $\boldsymbol{z}$ by the Swendsen-Wang graph partition algorithm \citep{swendsen1987nonuniversal} with the weighted Potts prior. Full conditionals for other parameters can be derived in a standard manner. Hyperpriors and hyperparameters are discussed in Supplementary Materials.

In stage one, the main parameters of interest are $\boldsymbol{z}$, $\tilde{\bfbeta}_x$, and $\bfLambda$. We estimate the posterior inclusion probability of metabolite $i_m$ by the posterior mean of $z_{i_m}$. We then control FDR at level $\alpha$ \citep{morris2008bayesian}. We provide details of FDR control in Supplementary Materials.

Then, in stage two, we estimate $\tilde{\bfB}_a$ from $\bsX_i = \tilde{\bfB}_a\bsA_i + \tilde{\bfB}_c\bsC_i + \tilde{\bfepsilon}_{x,i}$ in (\ref{eq:c4_mediator_regression_working}) by imposing a pathway constraint on $\tilde{\bfB}_a$, i.e., $\tilde{\bfB}_a = \bfB'_a \circ(\hat{\bfLambda}\bfDelta^\top)$, where the $(i_x, i_a)$ entry in $\hat{\bfLambda}\bfDelta^\top$ is non-zero if and only if there are pathways from microbial gene $i_a$ to metabolic feature $i_x$. We use the posterior estimate $\hat{\bfLambda}$ in the estimation of $\bfB_a$ and $\bfbeta_m$, hence the aggregated average NIE is estimated by 
\begin{align}
    \widehat{\text{NIE}}(\bfa, \bfa^*) = (\bfa - \bfa^*)\hat{\bfB}_a^\top\hat{\bfbeta}_m, \label{eq:c4_agg_NIE}
\end{align}
and the average decomposed NIE on the pathway from exposure $i_a$ to the outcome, mediated through metabolite $i_m$ is estimated by,
\begin{align}
    \widehat{\text{NIE}}_{i_a \rightarrow i_m}(a_{i_a}, a^*_{i_a}) = (a_{i_a} - a^*_{i_a})\hat{b}_{a,i_a, i_m}\hat{\beta}_{m,i_m}, \label{eq:c4_decomp_NIE}
\end{align}
where $\hat{\bfB}_a = (\hat{\bfLambda}^\top\hat{\bfLambda})^{-1}\hat{\bfLambda}^\top\hat{\bfB}'_a\circ(\hat{\bfLambda}\bfDelta^\top)$ 
and $\hat{\bfbeta}_m = \hat{\bfLambda}^\top\hat{\tilde{\bfbeta}}_x$.

\section{Simulations}\label{sec:simulation}

We conduct simulation studies under extensive settings to evaluate the performance of the proposed method on NIE estimation. Simulation settings vary by sample size ($n$), data dimensions ($p_a, p_m, p_x$), and signal-to-noise ratio $\text{SNR}$. For each setting, results are reported based on 20 data replicates. 

We vary the sample size $n\in\{100, 300, 500, 1000\}$. We set $p_a = p_m = p_x$ in all settings for simplicity, represented by $p$, and $p\in\{100, 300, 500, 1000\}$. The signal-to-noise-ratio $\text{SNR}\in\{5, 10\}$, which is determined on the mouse body weight dataset that is be analysis in Section \ref{sec:applications}. Exposures $\bsA_i$ and covariates $\bsC_i$ are generated from independent centered Gaussian distributions. Mediators $\bsM_i$ and mediator proxies $\bsX_i$ are generated according to the underlying models in Section \ref{sec:method_model_underlying}. The exposure-mediator links and the true proxy-mediator annotation are generated randomly, and the mediator network will follow the Barabasi-Albert model \citep{albert2002statistical}. 

Model performance on NIE estimation are evaluated using the Mean Squared Error (MSE) between the estimated and true NIEs. We compare our approach (BMAIMN) with the classic structural equation (SE) model and the BSLMM model for mediation analysis in high-dimensional omics data \citep{song2020bayesian}, both ignoring network structure. Because competing methods assume observed mediators and thus do not directly estimate NIEs through latent mediators, we report the results on NIE estimation through mediator proxies, as we have shown in Section \ref{sec:method_model_working} that the NIE through mediator proxies equal to the NIE through actual mediators. The MSE is reported in average and standard deviation evaluated across replicates.

\begin{table}[t]
    \spacingset{1}
    \centering
    \caption{The average Mean Squared Error (MSE) for aggregated Natural Indirect Effect (NIE) estimation across 20 data replicates under all simulation settings for the proposed method (BMAIMN), Structural Equation (SE) and BSLMM.}
    \begin{tabular}{r r c c c c c c}
    \hline\hline
                                & \multirow{2}{*}{Method} & \multicolumn{3}{c}{SNR = 5}  & \multicolumn{3}{c}{SNR = 10}\\
                                                         && $p=100$ & $p=500$ & $p=1000$ & $p=100$ & $p=500$ & $p=1000$ \\
    \hline
    \multirow{3}{*}{$n=100$}    & BMAIMN    & 0.929 & \bf0.240 & \bf0.118 & 0.944 & \bf0.237 & \bf0.123 \\
                                & SE     & $>10^6$ & -- & -- & $>10^3$ & -- & -- \\
                                & BSLMM  & \bf0.918 & 0.355 & 0.261 & \bf0.888 & 0.329 & 0.247 \\
    \hline
    \multirow{3}{*}{$n=300$}    & BMAIMN    & \bf0.314 & \bf0.079 & \bf0.075 & \bf0.283 & \bf0.047 & \bf0.053 \\
                                & SE     & 1.763 & -- & -- & 1.131 & -- & -- \\
                                & BSLMM  & 0.475 & 0.148 & 0.113 & 0.443 & 0.142 & 0.123 \\
    \hline
    \multirow{3}{*}{$n=500$}    & BMAIMN    & \bf0.255 & \bf0.037 & \bf0.026 & \bf0.253 & \bf0.033 & \bf0.010 \\
                                & SE     & 0.602 & $>10^3$ & -- & 0.433 & $>10^4$ & -- \\
                                & BSLMM  & 0.364 & 0.109 & 0.086 & 0.347 & 0.097 & 0.084 \\
    \hline
    \multirow{3}{*}{$n=1000$}   & BMAIMN    & 0.246 & \bf0.030 & \bf0.002 & 0.244 & \bf0.028 & \bf0.001 \\
                                & SE     & \bf0.216 & $>10^2$ & $>10^4$ & \bf0.182 & $>10^4$ & $>10^3$ \\
                                & BSLMM  & 0.308 & 0.059 & 0.047 & 0.299 & 0.050 & 0.042
                                \\
    \hline
    \bottomrule
    \end{tabular}
    \label{tab:simulation_ie}
\end{table}

Table \ref{tab:simulation_ie} reports the average Mean Squared Error (MSE) for aggregated Natural Indirect Effect (NIE) estimation across 20 data replicates, for the proposed method (BMAIMN), the Structural Equation approach (SE), and BSLMM \citep{song2020bayesian}, under all combinations of sample size, dimensionality, and signal-to-noise ratio. Overall, BMAIMN achieves the lowest MSE in nearly all high-dimensional settings, and its advantage over the competing methods widens as $p$ increases relative to $n$. For instance, at $n=1000$, BMAIMN's MSE drops to 0.002 ($\text{SNR}=5$) and 0.001 ($\text{SNR}=10$) when $p=1000$, roughly two orders of magnitude smaller than BSLMM's corresponding errors (0.047 and 0.042). BMAIMN's performance also improves consistently as $n$ increases and as SNR increases, reflecting the expected gains from more data and cleaner signal. 

SE performs reasonably only in the low-dimensional regime where $n$ is substantially larger than $p$. However, its performance deteriorates sharply as $p$ approaches or exceeds $n$ and fails to produce valid estimates altogether whenever $p>n$, reflecting the classical breakdown of structural equation modeling in high-dimensional, non-identifiable settings. BSLMM produces valid and comparatively reasonable estimates across all  combinations. While it marginally outperforms BMAIMN in the ($n = 100$, $p = 100$), as $n$ and $p$ increases, BSLMM is consistently surpassed by BMAIMN, which achieves substantially lower MSE.

These results indicate that the proposed BMAIMN offers the most robust and accurate NIE estimation across the range of sample sizes and dimensions considered, with its relative advantage most pronounced in high-dimensional regimes where SE is inapplicable and BSLMM's accuracy plateaus.

\section{Applications}\label{sec:applications}

We analyze a longitudinal mouse dataset to investigate causal pathways linking gut microbial functional genes to obesity through fecal metabolites. Seventy-three mice were profiled at weeks 0 and 10 using metagenomic sequencing and untargeted LC-MS-based fecal metabolomics. Sequencing reads with mapping quality (MAPQ) below 20 were excluded, and gene abundances were normalized via RPKM and annotated to KEGG Orthology (KO) groups using the Genome Taxonomy Database \citep{parks2022gtdb}. Metabolic features were detected, aligned, and filtered based on signal-to-noise ratio using asari \citep{li2023trackable}, and annotated to candidate KEGG compounds using MetaboAnalyst’s compound name mapping module \citep{pang2024metaboanalyst}. Metabolic features from all analytical modes, including HILIC and reversed-phase (RP) chromatography in both positive and negative ionization modes, were combined for the analysis. Prior-knowledge networks linking microbial genes to metabolites and linking metabolites to one another were constructed from KEGG reaction data (downloaded on May 30, 2024) based on known metabolic reactions. 

Obesity was defined as the standardized percentage change in body weight from weeks 0 to 10. After excluding two mice with incomplete follow-up, seventy-one mice were retained for analysis. The processed dataset comprised 188 KO gene groups and 220 LC-MS metabolic features mapping to 219 metabolites. Exposures were defined as the change in normalized KO functional gene abundance between weeks 0 and 10, and observed proxies for mediators as the corresponding change in metabolic feature intensity.

\begin{figure}[!ht]
    \spacingset{1}
    \centering
    \includegraphics[width=\linewidth]{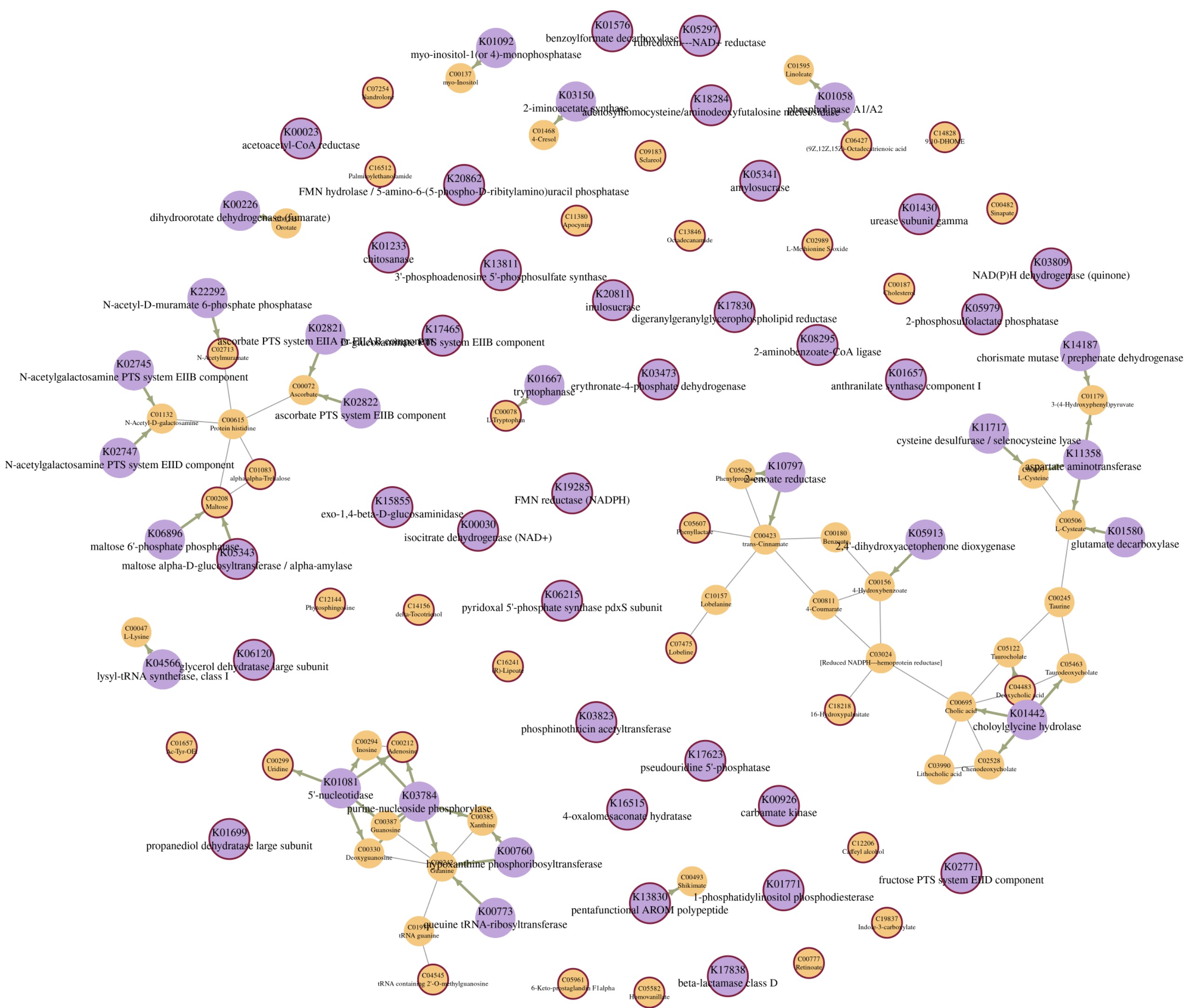}
    \caption{Identified causal mediation pathway from microbial gene groups to obesity through fecal metabolites, with metabolites and gene groups exhibiting a direct effect, and six notable metabolic pathways along the mediation route highlighted. Purple nodes denote KEGG Orthology (KO) gene groups; yellow nodes denote metabolites. Directed edges denote the identified causal mediation pathway; undirected edges denote metabolite-metabolite connections from the biochemical reaction network. A red outline on a yellow node indicates a metabolite associated with the outcome; a red outline on a purple node indicates a gene group with an identified direct effect on the outcome.}
    \label{fig:main_results}
\end{figure}

We apply BMAIMN to estimate the natural indirect effects (NIEs) of microbial gene groups on the obesity outcome mediated through fecal metabolites, while simultaneously identifying metabolites significantly associated with the outcome and gene groups exhibiting a significant direct effect. The resulting mediation pathway, along with the selected metabolites and gene groups, is displayed in Figure \ref{fig:main_results}.

\begin{figure}[t]
    \spacingset{1}
    \centering
    \includegraphics[width=0.8\linewidth]{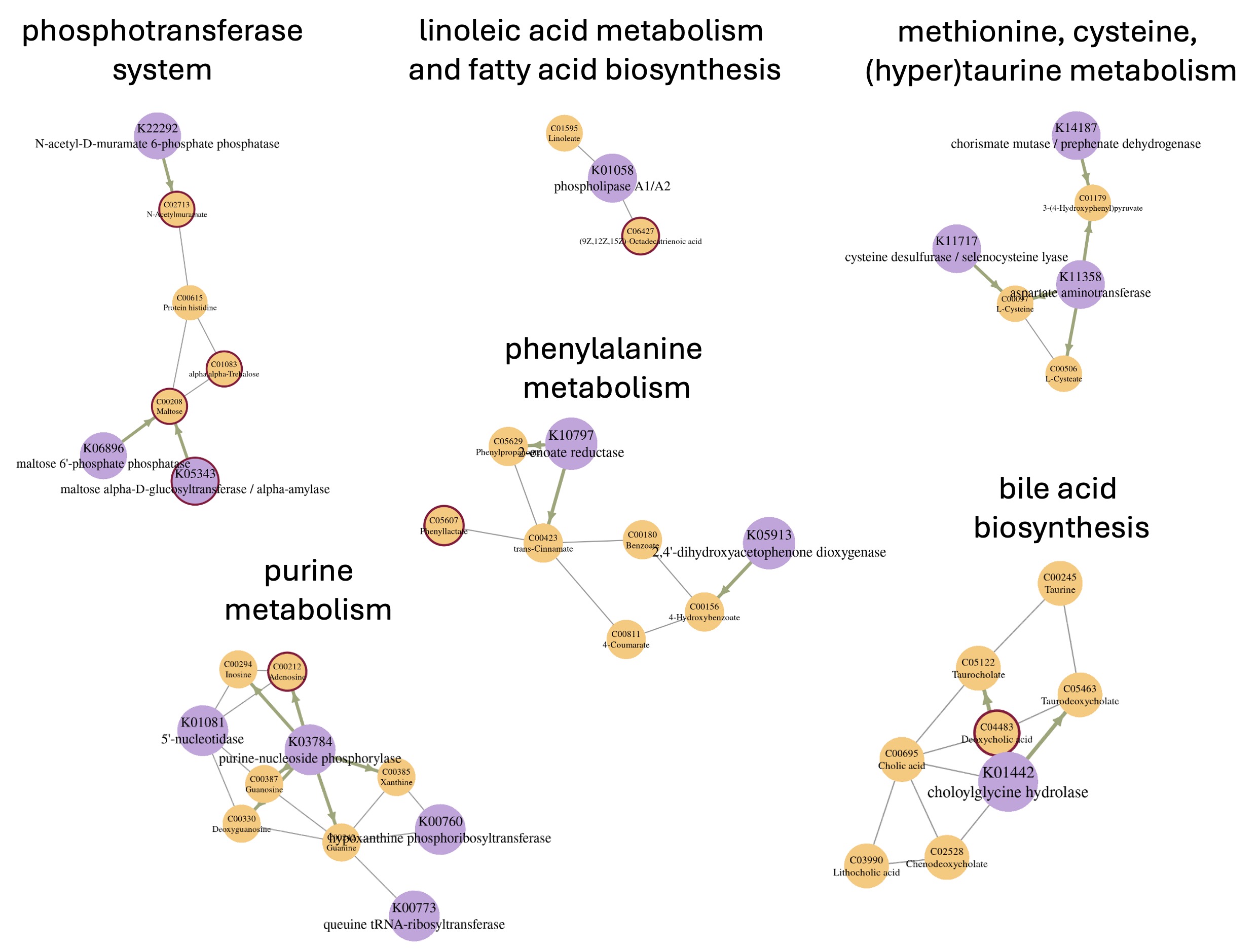}
    \caption{Groups of metabolites belonging to six metabolic pathways identified along the causal mediation pathway.}
    \label{fig:results_pathway}
\end{figure}

Since BMAIMN decomposes the total effect of gut microbiome on the obesity outcome into a component mediated by metabolites and a component acting directly, a metabolic pathway appearing on the causal mediation pathway is evidence that its metabolites, not just the responsible microbial genes, carry the outcome-relevant signal, which has direct bearing on where an intervention should be aimed. In particular, we find six metabolic pathways on the causal mediation pathway as shown in Figure \ref{fig:results_pathway}, the phosphotransferase system \citep{turnbaugh2008diet, greenblum2012metagenomic, liu2017gut}, purine metabolism \citep{furuhashi2020new, yun2021temporal}, linoleic acid metabolism and fatty acid biosynthesis \citep{miyamoto2019gut, takeuchi2023fatty}, phenylalanine metabolism \citep{adams2011emerging, payab2022metabolomics}, methionine/cysteine/(hyper)taurine metabolism \citep{bae2022beneficial, olsen2024dietary, lee2025cysteine}, and bile acid biosynthesis \citep{haeusler2016increased, cai2024high}. Each has been independently linked to obesity or body-weight regulation in prior microbiome or metabolomic studies, which supports the biological plausibility of the pathways selected by BMAIMN. We provide the pathway information, along with the confidence interval of indirect effect (IE) in Table \ref{tab:real_ie_ci}.

\begin{table}[t]
    \spacingset{1}
    \centering
    \footnotesize
    \caption{Six metabolic pathways with point estimate (Mean) and 90\% Confidence Interval (CI) of indirect effect (IE). }
    \begin{tabular}{r c c}
    \hline\hline
    \bf Pathway & \bf Mean $(\times 10^{-2})$ & \bf Confidence Interval $(\times 10^{-2})$ \\
    \hline
    Phosphotransferase system  & $3.02$ & $(2.44, 3.19)$\\
    Linoleic acid metabolism and fatty acid biosynthesis & $3.30$ & $(0.31, 9.44)$ \\
    Methionine, cysteine, (hyper)taurine metabolism & $0.34$ & $(0.02, 2.99)$ \\
    Phenylalanine metabolism & $5.81$ & $(0.00, 23.23)$ \\
    Bile acid biosynthesis & $-1.86$ & $(0.37, -8.65)$ \\
    Purine metabolism & $-0.92$ & $(-2.80, -4.29)$ \\
    \hline
    \bottomrule
    \end{tabular}
    \label{tab:real_ie_ci}
\end{table}

Among the six metabolic pathways identified along the causal mediation route, the parent KO gene groups exhibit no significant direct effect on the obesity outcome for five of them (purine metabolism, linoleic acid metabolism and fatty acid biosynthesis, phenylalanine metabolism, methionine/cysteine/(hyper)taurine metabolism, and bile acid biosynthesis). That is, the entirety of the gene group's estimated effect is accounted for by its natural indirect effect (NIE) through the corresponding metabolites. This result suggests these five pathways fully mediate the relationship between microbial genes and body weight. From an intervention standpoint, this full mediation implies that targeting the relevant metabolism directly (e.g., through diet, prebiotics, or pharmacologic modulation) should be sufficient to alter the outcome attributable to these gene groups, without needing to intervene on the upstream microbial genes themselves.

The phosphotransferase system (PTS) pathway departs from this pattern. One of its parent gene groups, K05343 (treS; maltose alpha-D-glucosyltransferase/alpha-amylase), shows a direct effect (DE: $-0.22$) alongside a smaller but oppositely signed indirect effect mediated through C00208 (Maltose, IE: $0.056$). Because the DE dominates the total effect and acts in the opposite direction from the IE, the metabolite-mediated pathway through C00208 only partially offsets the gene's direct association with the outcome. This is the only one of the six pathways for which the metabolome-derived NIE does not fully capture the gene group's influence on body weight, implying that an intervention targeting C00208 alone would be insufficient.

At the other extreme, many KO gene groups show no identified mediation pathway at all, so their total effect on the outcome is entirely direct. For example, K01771 (plc; 1-phosphatidylinositol phosphodiesterase) has a direct effect of $0.186$; phospholipase C and related lipid-signaling pathways have previously been shown to influence body weight and obesity regulation \citep{spires2005activity, hirata2011genetic}. Similarly, K00023 (phbB; acetoacetyl-CoA reductase) has a direct effect of $0.137$. Prior work indicates that greater acetoacetyl-CoA reductase activity increases synthesis of 3-hydroxybutyrate (3-HB), which suppresses fat breakdown and favors fat mass retention, consistent with body weight gain \citep{mierziak20213}. In contrast, K05341 (ams; amylosucrase) has a direct effect of $-0.202$: amylosucrase-modified starches increase the proportion of slowly digestible and resistant starch, which suppresses insulin signaling, reduces fat accumulation, and promotes body weight loss and anti-obesity effects \citep{lee2018amelioration, li2021effects}. For these gene groups, none of the profiled metabolites account for their association with body weight, so any intervention would need to target the microbial genes or their host taxa directly, since no downstream metabolite offers an equivalent point of control. We provide a complete list of causal mediation pathway and direct effect with identifiers and their functional names in Supplementary Materials. 

\section{Conclusion and Discussion}\label{sec:conclusion}

This paper addressed the challenge of conducting causal mediation analysis in the integrative analysis of gut microbiome and fecal metabolome, where existing methods fall short in three ways. First, mediation frameworks with multiple exposures and multiple mediators remain underdeveloped relative to single-exposure or single-mediator settings. Second, the metabolites that serve as mediators are not directly observed: untargeted LC-MS metabolomics yields features whose correspondence to true metabolites is ambiguous, so any mediation analysis built on features alone risks misattributing effects. Third, the microbiome-metabolome system is structured as a three-layer network and prior methods largely ignore this network topology, treating mediators as an unstructured collection rather than biologically connected entities. The proposed BMAIMN enables the estimation of NIE of microbial genes on a health outcome through metabolite mediators. An underlying model first defines the NIE in terms of latent metabolites; a working model then re-expresses this quantity in terms of observed feature via a linear annotation model, and it was shown that the aggregated NIE is invariant to this substitution (estimation through proxies recovers the same effect as estimation through the true unobserved mediators). Simulation studies across a range of sample sizes, dimensions, and signal-to-noise ratios demonstrated that BMAIMN consistently achieves lower NIE estimation error than a classical structural equation approach and a high-dimensional Bayesian mediation competitor, with the advantage most pronounced in high-dimensional regimes where the structural equation approach breaks down entirely. Applying BMAIMN to a longitudinal mouse microbiome-metabolome dataset recovered a biologically interpretable mediation pathway linking microbial functional gene groups to obesity through six metabolic pathways, each independently supported by prior obesity literature. The analysis further distinguished gene groups whose effect on body weight is fully mediated by metabolites, one pathway with a partially offsetting direct and indirect effect, and gene groups acting entirely outside the profiled metabolome. The decomposition carries direct implications for whether an intervention should target host metabolism or the microbiome itself.

It is worth noting that the annotation model is fundamentally a measurement error model, where observed features are treated as noisy and uncertain proxies for latent metabolites. This structure is more general than the network-integration setting considered in this paper. In particular, the same measurement error formulation could support mediation analysis within a single data modality where measurement error is present, without requiring a metabolic network. For example, conducting mediation analysis through latent metabolite factors using only untargeted metabolomics features as noisy measurements of those factors. It represents a natural and direct methodological extension of the annotation model to broader latent-mediator problems for future work. 

\section*{Funding}

This work was supported in part by grants from the National Institute on Drug Abuse (R01DA048993), the National Institute of Mental Health (R01MH105561), and the National Institute of General Medical Sciences (R01GM124061).

\section*{Data Availability}

The longitudinal mouse dataset that support the findings in this paper are private and may be available by sending an email request to corresponding authors.

\bibliographystyle{apalike} 
\bibliography{reference}       

@article{chong2017computational,
  title={Computational approaches for integrative analysis of the metabolome and microbiome},
  author={Chong, Jasmine and Xia, Jianguo},
  journal={Metabolites},
  volume={7},
  number={4},
  pages={62},
  year={2017},
  publisher={MDPI}
}

@article{zierer2018fecal,
  title={The fecal metabolome as a functional readout of the gut microbiome},
  author={Zierer, Jonas and Jackson, Matthew A and Kastenm{\"u}ller, Gabi and Mangino, Massimo and Long, Tao and Telenti, Amalio and Mohney, Robert P and Small, Kerrin S and Bell, Jordana T and Steves, Claire J and others},
  journal={Nature Genetics},
  volume={50},
  number={6},
  pages={790--795},
  year={2018},
  publisher={Nature Publishing Group}
}

@article{turnbaugh2009core,
  title={A core gut microbiome in obese and lean twins},
  author={Turnbaugh, Peter J and Hamady, Micah and Yatsunenko, Tanya and Cantarel, Brandi L and Duncan, Alexis and Ley, Ruth E and Sogin, Mitchell L and Jones, William J and Roe, Bruce A and Affourtit, Jason P and others},
  journal={Nature},
  volume={457},
  number={7228},
  pages={480--484},
  year={2009},
  publisher={Nature Publishing Group UK London}
}

@article{pedersen2016human,
  title={Human gut microbes impact host serum metabolome and insulin sensitivity},
  author={Pedersen, Helle Krogh and Gudmundsdottir, Valborg and Nielsen, Henrik Bj{\o}rn and Hyotylainen, Tuulia and Nielsen, Trine and Jensen, Benjamin AH and Forslund, Kristoffer and Hildebrand, Falk and Prifti, Edi and Falony, Gwen and others},
  journal={Nature},
  volume={535},
  number={7612},
  pages={376--381},
  year={2016},
  publisher={Nature Publishing Group UK London}
}

@article{ma2024bayesian,
  title={Bayesian functional analysis for untargeted metabolomics data with matching uncertainty and small sample sizes},
  author={Ma, Guoxuan and Kang, Jian and Yu, Tianwei},
  journal={Briefings in Bioinformatics},
  volume={25},
  number={3},
  pages={bbae141},
  year={2024},
  publisher={Oxford University Press}
}

@article{baron1986moderator,
  title={The moderator--mediator variable distinction in social psychological research: Conceptual, strategic, and statistical considerations.},
  author={Baron, Reuben M and Kenny, David A},
  journal={Journal of Personality and Social Psychology},
  volume={51},
  number={6},
  pages={1173},
  year={1986},
  publisher={American Psychological Association}
}

@article{albert2008mediation,
  title={Mediation analysis via potential outcomes models},
  author={Albert, Jeffrey M},
  journal={Statistics in Medicine},
  volume={27},
  number={8},
  pages={1282--1304},
  year={2008},
  publisher={Wiley Online Library}
}

@article{vanderweele2014mediation,
  title={Mediation analysis with multiple mediators},
  author={VanderWeele, Tyler and Vansteelandt, Stijn},
  journal={Epidemiologic Methods},
  volume={2},
  number={1},
  pages={95--115},
  year={2014},
  publisher={De Gruyter}
}

@article{song2020bayesian,
  title={Bayesian shrinkage estimation of high dimensional causal mediation effects in omics studies},
  author={Song, Yanyi and Zhou, Xiang and Zhang, Min and Zhao, Wei and Liu, Yongmei and Kardia, Sharon LR and Diez Roux, Ana V and Needham, Belinda L and Smith, Jennifer A and Mukherjee, Bhramar},
  journal={Biometrics},
  volume={76},
  number={3},
  pages={700--710},
  year={2020},
  publisher={Oxford University Press}
}

@phdthesis{xu2024bayesian,
  title={Bayesian Mediation Analysis of Large-scale Complex Imaging Data: Method, Theory and Computation},
  school={University of Michigan},
  author={Xu, Yuliang},
  year={2024}
}

@article{wang2019bayesian,
  title={Bayesian hidden Markov models for dependent large-scale multiple testing},
  author={Wang, Xia and Shojaie, Ali and Zou, Jian},
  journal={Computational Statistics \& Data Analysis},
  volume={136},
  pages={123--136},
  year={2019},
  publisher={Elsevier}
}

@article{zhao2024mediation,
  title={Mediation Analysis with Multiple Exposures and Multiple Mediators},
  author={Zhao, Yi},
  journal={Statistics in Medicine},
  volume={43},
  number={25},
  pages={4887--4898},
  year={2024},
  publisher={Wiley Online Library}
}

@article{derkach2019high,
  title={High dimensional mediation analysis with latent variables},
  author={Derkach, Andriy and Pfeiffer, Ruth M and Chen, Ting-Huei and Sampson, Joshua N},
  journal={Biometrics},
  volume={75},
  number={3},
  pages={745--756},
  year={2019},
  publisher={Wiley Online Library}
}

@article{miovcevic2019tutorial,
  title={A tutorial in Bayesian mediation analysis with latent variables},
  author={Mio{\v{c}}evi{\'c}, Milica},
  journal={Methodology},
  year={2019},
  publisher={Hogrefe Publishing}
}

@article{sohn2022compositional,
  title={A compositional mediation model for a binary outcome: Application to microbiome studies},
  author={Sohn, Michael B and Lu, Jiarui and Li, Hongzhe},
  journal={Bioinformatics},
  volume={38},
  number={1},
  pages={16--21},
  year={2022},
  publisher={Oxford University Press}
}

@article{kartiosuo2024hypothesis,
  title={Hypothesis-driven mediation analysis for compositional data: An application to gut microbiome},
  author={Kartiosuo, Noora and Nevalainen, Jaakko and Raitakari, Olli and Pahkala, Katja and Auranen, Kari},
  journal={Biostatistics \& Epidemiology},
  volume={8},
  number={1},
  pages={e2360375},
  year={2024},
  publisher={Taylor \& Francis}
}

@article{liang2024relationships,
  title={Relationships among the gut microbiome, brain networks, and symptom severity in schizophrenia patients: A mediation analysis},
  author={Liang, Liqin and Li, Shijia and Huang, Yuanyuan and Zhou, Jing and Xiong, Dongsheng and Li, Shaochuan and Li, Hehua and Zhu, Baoyuan and Li, Xiaobo and Ning, Yuping and others},
  journal={NeuroImage: Clinical},
  volume={41},
  pages={103567},
  year={2024},
  publisher={Elsevier}
}

@article{zhang2018distance,
  title={A distance-based approach for testing the mediation effect of the human microbiome},
  author={Zhang, Jie and Wei, Zhi and Chen, Jun},
  journal={Bioinformatics},
  volume={34},
  number={11},
  pages={1875--1883},
  year={2018},
  publisher={Oxford University Press}
}

@article{zhang2021mediation,
  title={Mediation effect selection in high-dimensional and compositional microbiome data},
  author={Zhang, Haixiang and Chen, Jun and Feng, Yang and Wang, Chan and Li, Huilin and Liu, Lei},
  journal={Statistics in medicine},
  volume={40},
  number={4},
  pages={885--896},
  year={2021},
  publisher={Wiley Online Library}
}

@article{kan2025causal,
  title={The Causal Role of the Gut Microbiota--Plasma Metabolome Axis in Myeloproliferative Neoplasm Pathogenesis: A Mendelian Randomization and Mediation Analysis},
  author={Kan, Hao and Zhang, Ka and Mao, Aiqin and Geng, Li},
  journal={Metabolites},
  volume={15},
  number={8},
  pages={501},
  year={2025},
  publisher={MDPI}
}

@article{uppal2017xmsannotator,
  title={xMSannotator: an R package for network-based annotation of high-resolution metabolomics data},
  author={Uppal, Karan and Walker, Douglas I and Jones, Dean P},
  journal={Analytical chemistry},
  volume={89},
  number={2},
  pages={1063--1067},
  year={2017},
  publisher={ACS Publications}
}

@article{schrimpe2016untargeted,
  title={Untargeted metabolomics strategies—challenges and emerging directions},
  author={Schrimpe-Rutledge, Alexandra C and Codreanu, Simona G and Sherrod, Stacy D and McLean, John A},
  journal={Journal of the American Society for Mass Spectrometry},
  volume={27},
  number={12},
  pages={1897--1905},
  year={2016},
  publisher={ACS Publications}
}

@article{jin2022feature,
  title={Feature selection and classification over the network with missing node observations},
  author={Jin, Zhuxuan and Kang, Jian and Yu, Tianwei},
  journal={Statistics in Medicine},
  volume={41},
  number={7},
  pages={1242--1262},
  year={2022},
  publisher={Wiley Online Library}
}

@article{neal2000markov,
  title={Markov chain sampling methods for Dirichlet process mixture models},
  author={Neal, Radford M},
  journal={Journal of Computational and Graphical Statistics},
  volume={9},
  number={2},
  pages={249--265},
  year={2000},
  publisher={Taylor \& Francis}
}

@article{ishwaran2001gibbs,
  title={Gibbs sampling methods for stick-breaking priors},
  author={Ishwaran, Hemant and James, Lancelot F},
  journal={Journal of the American Statistical Association},
  volume={96},
  number={453},
  pages={161--173},
  year={2001},
  publisher={Taylor \& Francis}
}

@article{polson2013bayesian,
  title={Bayesian inference for logistic models using P{\'o}lya--Gamma latent variables},
  author={Polson, Nicholas G and Scott, James G and Windle, Jesse},
  journal={Journal of the American statistical Association},
  volume={108},
  number={504},
  pages={1339--1349},
  year={2013},
  publisher={Taylor \& Francis}
}

@article{swendsen1987nonuniversal,
  title={Nonuniversal critical dynamics in Monte Carlo simulations},
  author={Swendsen, Robert H and Wang, Jian-Sheng},
  journal={Physical Review Letters},
  volume={58},
  number={2},
  pages={86},
  year={1987},
  publisher={APS}
}

@article{morris2008bayesian,
  title={Bayesian analysis of mass spectrometry proteomic data using wavelet-based functional mixed models},
  author={Morris, Jeffrey S and Brown, Philip J and Herrick, Richard C and Baggerly, Keith A and Coombes, Kevin R},
  journal={Biometrics},
  volume={64},
  number={2},
  pages={479--489},
  year={2008},
  publisher={Wiley Online Library}
}

@article{albert2002statistical,
  title={Statistical mechanics of complex networks},
  author={Albert, R{\'e}ka and Barab{\'a}si, Albert-L{\'a}szl{\'o}},
  journal={Reviews of Modern Physics},
  volume={74},
  number={1},
  pages={47},
  year={2002},
  publisher={APS}
}

@article{parks2022gtdb,
  title={GTDB: an ongoing census of bacterial and archaeal diversity through a phylogenetically consistent, rank normalized and complete genome-based taxonomy},
  author={Parks, Donovan H and Chuvochina, Maria and Rinke, Christian and Mussig, Aaron J and Chaumeil, Pierre-Alain and Hugenholtz, Philip},
  journal={Nucleic acids research},
  volume={50},
  number={D1},
  pages={D785--D794},
  year={2022},
  publisher={Oxford University Press}
}

@article{li2023trackable,
  title={Trackable and scalable LC-MS metabolomics data processing using asari},
  author={Li, Shuzhao and Siddiqa, Amnah and Thapa, Maheshwor and Chi, Yuanye and Zheng, Shujian},
  journal={Nature Communications},
  volume={14},
  number={1},
  pages={4113},
  year={2023},
  publisher={Nature Publishing Group UK London}
}

@article{pang2024metaboanalyst,
  title={MetaboAnalyst 6.0: towards a unified platform for metabolomics data processing, analysis and interpretation},
  author={Pang, Zhiqiang and Lu, Yao and Zhou, Guangyan and Hui, Fiona and Xu, Lei and Viau, Charles and Spigelman, Aliya F and MacDonald, Patrick E and Wishart, David S and Li, Shuzhao and others},
  journal={Nucleic acids research},
  volume={52},
  number={W1},
  pages={W398--W406},
  year={2024},
  publisher={Oxford University Press}
}

@article{liu2017gut,
  title={Gut microbiome and serum metabolome alterations in obesity and after weight-loss intervention},
  author={Liu, Ruixin and Hong, Jie and Xu, Xiaoqiang and Feng, Qiang and Zhang, Dongya and Gu, Yanyun and Shi, Juan and Zhao, Shaoqian and Liu, Wen and Wang, Xiaokai and others},
  journal={Nature Medicine},
  volume={23},
  number={7},
  pages={859--868},
  year={2017},
  publisher={Nature Publishing Group US New York}
}

@article{turnbaugh2008diet,
  title={Diet-induced obesity is linked to marked but reversible alterations in the mouse distal gut microbiome},
  author={Turnbaugh, Peter J and B{\"a}ckhed, Fredrik and Fulton, Lucinda and Gordon, Jeffrey I},
  journal={Cell Host \& Microbe},
  volume={3},
  number={4},
  pages={213--223},
  year={2008},
  publisher={Elsevier}
}

@article{greenblum2012metagenomic,
  title={Metagenomic systems biology of the human gut microbiome reveals topological shifts associated with obesity and inflammatory bowel disease},
  author={Greenblum, Sharon and Turnbaugh, Peter J and Borenstein, Elhanan},
  journal={Proceedings of the National Academy of Sciences},
  volume={109},
  number={2},
  pages={594--599},
  year={2012},
  publisher={National Academy of Sciences}
}

@article{yun2021temporal,
  title={Temporal relationship between body mass index and uric acid and their joint impact on blood pressure in children and adults: the Bogalusa Heart Study},
  author={Yun, Miaoying and Zhang, Tao and Li, Shengxu and Wang, Xuan and Fan, Lijun and Yan, Yinkun and Bazzano, Lydia and He, Jiang and Chen, Wei},
  journal={International Journal of Obesity},
  volume={45},
  number={7},
  pages={1457--1463},
  year={2021},
  publisher={Nature Publishing Group UK London}
}

@article{furuhashi2020new,
  title={New insights into purine metabolism in metabolic diseases: role of xanthine oxidoreductase activity},
  author={Furuhashi, Masato},
  journal={American Journal of Physiology-Endocrinology and Metabolism},
  volume={319},
  number={5},
  pages={E827--E834},
  year={2020},
  publisher={American Physiological Society Bethesda, MD}
}

@article{miyamoto2019gut,
  title={Gut microbiota confers host resistance to obesity by metabolizing dietary polyunsaturated fatty acids},
  author={Miyamoto, Junki and Igarashi, Miki and Watanabe, Keita and Karaki, Shin-ichiro and Mukouyama, Hiromi and Kishino, Shigenobu and Li, Xuan and Ichimura, Atsuhiko and Irie, Junichiro and Sugimoto, Yukihiko and others},
  journal={Nature Communications},
  volume={10},
  number={1},
  pages={4007},
  year={2019},
  publisher={Nature Publishing Group UK London}
}

@article{takeuchi2023fatty,
  title={Fatty acid overproduction by gut commensal microbiota exacerbates obesity},
  author={Takeuchi, Tadashi and Kameyama, Keishi and Miyauchi, Eiji and Nakanishi, Yumiko and Kanaya, Takashi and Fujii, Takayoshi and Kato, Tamotsu and Sasaki, Takaharu and Tachibana, Naoko and Negishi, Hiroki and others},
  journal={Cell Metabolism},
  volume={35},
  number={2},
  pages={361--375},
  year={2023},
  publisher={Elsevier}
}

@article{adams2011emerging,
  title={Emerging perspectives on essential amino acid metabolism in obesity and the insulin-resistant state},
  author={Adams, Sean H},
  journal={Advances in Nutrition},
  volume={2},
  number={6},
  pages={445--456},
  year={2011},
  publisher={Oxford University Press}
}

@article{payab2022metabolomics,
  title={Metabolomics prospect of obesity and metabolic syndrome; a systematic review},
  author={Payab, Moloud and Tayanloo-Beik, Akram and Falahzadeh, Khadijeh and Mousavi, Maryamossadat and Salehi, Saeede and Djalalinia, Shirin and Ebrahimpur, Mahbube and Rezaei, Nafiseh and Rezaei-Tavirani, Mostafa and Larijani, Bagher and others},
  journal={Journal of Diabetes \& Metabolic Disorders},
  volume={21},
  number={1},
  pages={889--917},
  year={2022},
  publisher={Springer}
}

@article{lee2025cysteine,
  title={Cysteine depletion triggers adipose tissue thermogenesis and weight loss},
  author={Lee, Aileen H and Orliaguet, Lucie and Youm, Yun-Hee and Maeda, Rae and Dlugos, Tamara and Lei, Yuanjiu and Coman, Daniel and Shchukina, Irina and Andhey, Prabhakar Sairam and Smith, Steven R and others},
  journal={Nature Metabolism},
  volume={7},
  number={6},
  pages={1204--1222},
  year={2025},
  publisher={Nature Publishing Group UK London}
}

@article{bae2022beneficial,
  title={Beneficial effects of taurine on metabolic parameters in animals and humans},
  author={Bae, Minkyung and Ahmed, Kainat and Yim, Jung-Eun},
  journal={Journal of Obesity \& Metabolic Syndrome},
  volume={31},
  number={2},
  pages={134},
  year={2022}
}

@article{olsen2024dietary,
  title={Dietary sulfur amino acid restriction in humans with overweight and obesity: a translational randomized controlled trial},
  author={Olsen, Thomas and Stolt, Emma and {\O}vreb{\o}, Bente and Elshorbagy, Amany and Tore, Elena C and Lee-{\O}deg{\aa}rd, Sindre and Troensegaard, Hannibal and Johannessen, Hanna and Doeland, Beate and Vo, Anna AD and others},
  journal={Journal of Translational Medicine},
  volume={22},
  number={1},
  pages={40},
  year={2024},
  publisher={Springer}
}

@article{haeusler2016increased,
  title={Increased bile acid synthesis and impaired bile acid transport in human obesity},
  author={Haeusler, Rebecca A and Camastra, Stefania and Nannipieri, Monica and Astiarraga, Brenno and Castro-Perez, Jose and Xie, Dan and Wang, Liangsu and Chakravarthy, Manu and Ferrannini, Ele},
  journal={The Journal of Clinical Endocrinology \& Metabolism},
  volume={101},
  number={5},
  pages={1935--1944},
  year={2016},
  publisher={Oxford University Press}
}

@article{cai2024high,
  title={High-fat diet-induced decreased circulating bile acids contribute to obesity associated with gut microbiota in mice},
  author={Cai, Haiying and Zhang, Junhui and Liu, Chang and Le, Thanh Ninh and Lu, Yuyun and Feng, Fengqin and Zhao, Minjie},
  journal={Foods},
  volume={13},
  number={5},
  pages={699},
  year={2024},
  publisher={MDPI}
}

@article{hirata2011genetic,
  title={Genetic defect in phospholipase C$\delta$1 protects mice from obesity by regulating thermogenesis and adipogenesis},
  author={Hirata, Masayuki and Suzuki, Mutsumi and Ishii, Rika and Satow, Reiko and Uchida, Takafumi and Kitazumi, Tomoya and Sasaki, Tsutomu and Kitamura, Tadahiro and Yamaguchi, Hideki and Nakamura, Yoshikazu and others},
  journal={Diabetes},
  volume={60},
  number={7},
  pages={1926--1937},
  year={2011},
  publisher={American Diabetes Association}
}

@article{spires2005activity,
  title={Activity-dependent regulation of synapse and dendritic spine morphology in developing barrel cortex requires phospholipase C-$\beta$1 signalling},
  author={Spires, Tara L and Moln{\'a}r, Zolt{\'a}n and Kind, Peter C and Cordery, Patricia M and Upton, A Louise and Blakemore, Colin and Hannan, Anthony J},
  journal={Cerebral Cortex},
  volume={15},
  number={4},
  pages={385--393},
  year={2005},
  publisher={Oxford University Press}
}

@article{mierziak20213,
  title={3-Hydroxybutyrate as a metabolite and a signal molecule regulating processes of living organisms},
  author={Mierziak, Justyna and Burgberger, Marta and Wojtasik, Wioleta},
  journal={Biomolecules},
  volume={11},
  number={3},
  pages={402},
  year={2021},
  publisher={MDPI}
}

@article{lee2018amelioration,
  title={Amelioration of obesity in high-fat diet-fed mice by chestnut starch modified by amylosucrase from Deinococcus geothermalis},
  author={Lee, Eun-Sook and Lee, Byung-Hoo and Shin, Dong Uk and Lim, Mi-Young and Chung, Won-Hyong and Park, Cheon-Seok and Baik, Moo-Yeol and Nam, Young-Do and Seo, Dong-Ho},
  journal={Food Hydrocolloids},
  volume={75},
  pages={22--32},
  year={2018},
  publisher={Elsevier}
}

@article{li2021effects,
  title={Effects and mechanisms of probiotics, prebiotics, synbiotics, and postbiotics on metabolic diseases targeting gut microbiota: a narrative review},
  author={Li, Hang-Yu and Zhou, Dan-Dan and Gan, Ren-You and Huang, Si-Yu and Zhao, Cai-Ning and Shang, AO and Xu, Xiao-Yu and Li, Hua-Bin},
  journal={Nutrients},
  volume={13},
  number={9},
  pages={3211},
  year={2021},
  publisher={MDPI}
}

\end{document}



\title{\bf Supplementary Materials for ''Bayesian Mediation Analysis for Integrative Microbiome -- Metabolome Networks with Latent Mediators and Uncertain Metabolite Annotation``}
\date{}
\maketitle

\spacingset{1.5}

\section*{S1. Hyperpriors}

We assume the error variance $\tilde{\epsilon}_{y,i}$ is centered Gaussian, i.e., $\tilde{\epsilon}_{y,i}\sim\mN(0,\sigma^2_y)$. The covariate effect follows a normal prior, i.e., $\bfbeta_c\sim\mN(\bfzero, \sigma^2_c\bfI)$. Denote $\text{Gamma}(a, b)$ the Gamma distribution and $\text{IG}(a, b)$ the inverse Gamma distribution, both with shape $a$ and rate $b$. We assign conjugate inverse Gamma priors on the error variances $\sigma^2_y$ and $\sigma^2$, the null component variance $\gamma_0$ and the alternative component cluster variances $\gamma_g$ for $g=1,\ldots,G$, i.e., $\sigma^2_y\sim\text{IG}(a_y, b_y)$, $\sigma^2\sim\text{IG}(a_\sigma, b_\sigma)$,  $\gamma_0\sim\text{IG}(a_{\gamma_0}, b_{\gamma_0})$, and ($\gamma_g\;|\;\beta_g) \sim \text{IG}(a_\gamma, \beta_g)$ for all $g$, where $a_y$, $a_\sigma$, $a_{\gamma_0}$, $a_{\gamma}$, $b_y$, $b_\sigma$ and $b_{\gamma_0}$ are hyperparameters, and $\beta_g$ has a conjugate Gamma prior with hyperparameters $a_\beta$ and $b_\beta$, i.e., $\beta_g \sim \text{Gamma}(a_\beta, b_\beta)$. For the alternative cluster means $m_g$ for all $g$, we assume a normal prior $(m_g \; | \; \sigma^2_g) \sim \text{N}(\mu_g, \sigma^2_g)$ with $\sigma^2_g \sim \text{IG}(a, b)$ where $\mu_{K_j}$, $a$ and $b$ are hyperparameters. For the prior variance $\sigma^2_\theta$ for the effect coefficients of upstream summary statistics, we assign a conjugate Inverse Gamma prior $\sigma^2_\theta\sim\text{IG}(a_\theta, b_\theta)$ where $a_\theta$ and $b_\theta$ are hyperparameters. 

\section*{S2. Hyperparameters}\label{sec:hyperparameter}

In all of our numerical experiments, including simulations and real applications, we use the same setting for all hyperparameters, most of which is adapted from \citet{ma2024bayesian}. Specifically,  we assign $\gamma_0\sim\text{IG}(10000, 1)$ to separate the null and alternative component under the assumption that the null distribution is tightly centered at 0. We assign $\sigma^2_g\sim\text{50, 50}$, $\gamma_g\sim\text{IG}(1000, \beta_g)$ with $\beta_g\sim\text{Gamma}(1000, 1)$, and $\rho_0=\rho_1=0.1$. We assign $\sigma^2\sim\text{IG}(5000, 2000)$, $\sigma^2_y\sim\text{IG}(1000, 1)$, $\sigma^2_c\sim\text{IG}(1000, 1000)$ and $\sigma^2_\theta\sim\text{IG}(1, 1)$. We suggest to initialize $\tilde{\bfbeta}_x$ and $\bfbeta_a$ from LASSO or Ridge regression with a magnitude threshold for sparsity, especially in high-dimensional setting. We use the same strategy of determining the number of clusters $G$ in the alternative component and the cluster means $\mu_g$ following  \citet{ma2024bayesian}. 

\section*{S3. FDR Control for Metabolites}

Following \citet{morris2008bayesian}, denote the metabolite-specific posterior inclusion probabilities as $u_1,\ldots, u_{p_m}$. We first sort $\{u_{i_m}\}^{p_m}_{i_m=1}$ in descending order to obtain $\{u_{(i_m)}\}^{p_m}_{i_m=1}$. Then, let $\phi_\alpha = u_{\xi}$ with $\xi = \max\{i_m^*: (i_m^*)^{-1}\sum_{i_m=1}^{i_m^*} (1-u_{(i_m)}) \le \alpha \}$. We determine metabolite $i_m$ as significant if $u_{i_m} > \phi_{\xi}$. We estimate the posterior confidence for feature-metabolite annotation $\bfLambda$ and the posterior feature effects $\bfbeta_x$ by their posterior means, denoted by $\hat{\tilde{\bfbeta}}_a$ and $\hat{\bflambda}$. Then, we determine feature $i_x$ annotates to metabolite $i_m$ if $i_m=\arg\max_{i'_m}\{\hat{\lambda}_{i_x,i'_m}\}$. For all our analyses, we employ a burn-in of 1000 steps followed by 9000 steps for inferences, and we set FDR $\alpha=0.2$. 

\section*{S4. Additional Results}\label{sec:results}

The list of causal pathways from KO identifier and their functional names to KEGG ID and their compound names is provided in Table A1. The indirect effect estimation is displayed in Figure A1. The list of gene groups with their functional names is provided in Table A2. The direct effect estimation is displayed in Figure A2. The list of identified metabolites that are associated with the body weight change with their names is provided in Table A3. 

\begingroup
  \centering
  \spacingset{1}
  \newpage
  \captionof*{table}{Table A1. Identified mediation pathways from KO gene groups through KEGG ID on body weight change, with their functional names.}
  \includegraphics[page=1, scale=0.73]{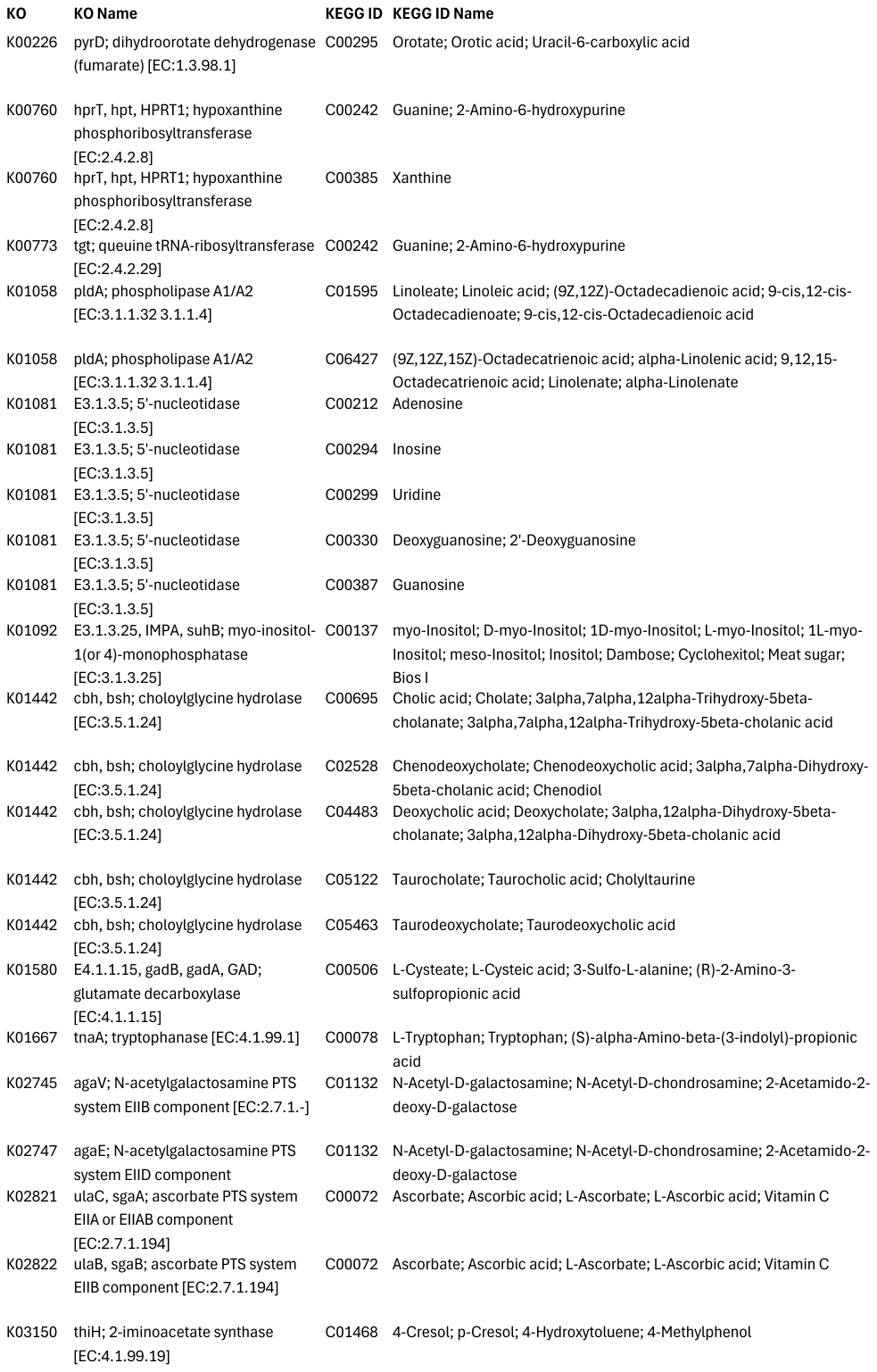}
  \label{tab:pathway}
  \newpage
  \captionof*{table}{Table A1. Identified mediation pathways from KO gene groups through KEGG ID on body weight change, with their functional names. (cont.)}
  \includegraphics[page=2, scale=0.73]{figures/pathway.pdf}%
  \addtocounter{table}{-1}
\endgroup

\begin{table}[]
    \centering
    \spacingset{1}
    \caption*{Table A2. Identified KO gene groups with direct effect with their functional names.}
    \includegraphics[width=\linewidth]{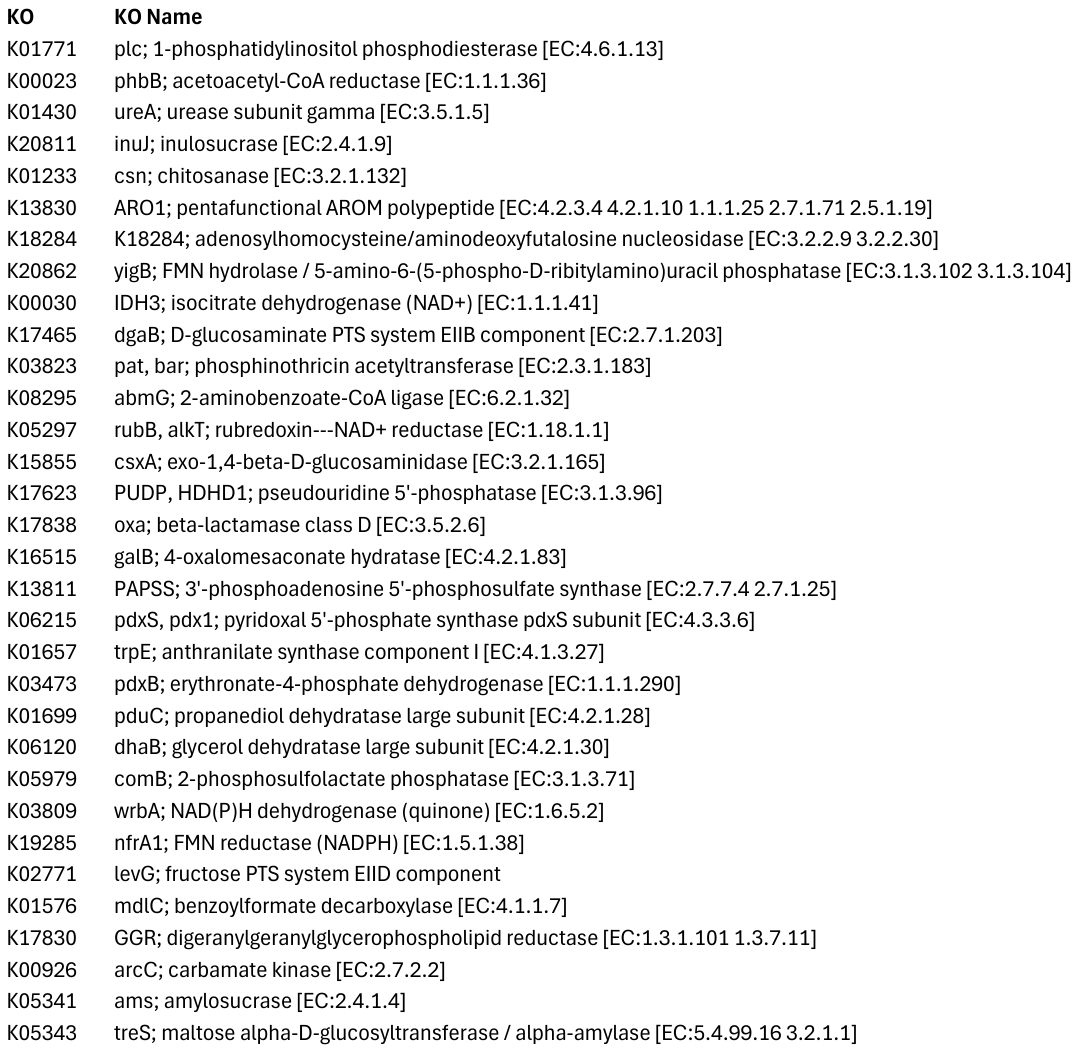}
    \label{tab:direct_effect}
\end{table}

\begin{table}[]
    \centering
    \spacingset{1}
    \caption*{Table A3. Identified metabolites that are associated with the body weight change with their names.}
    \includegraphics[width=\linewidth]{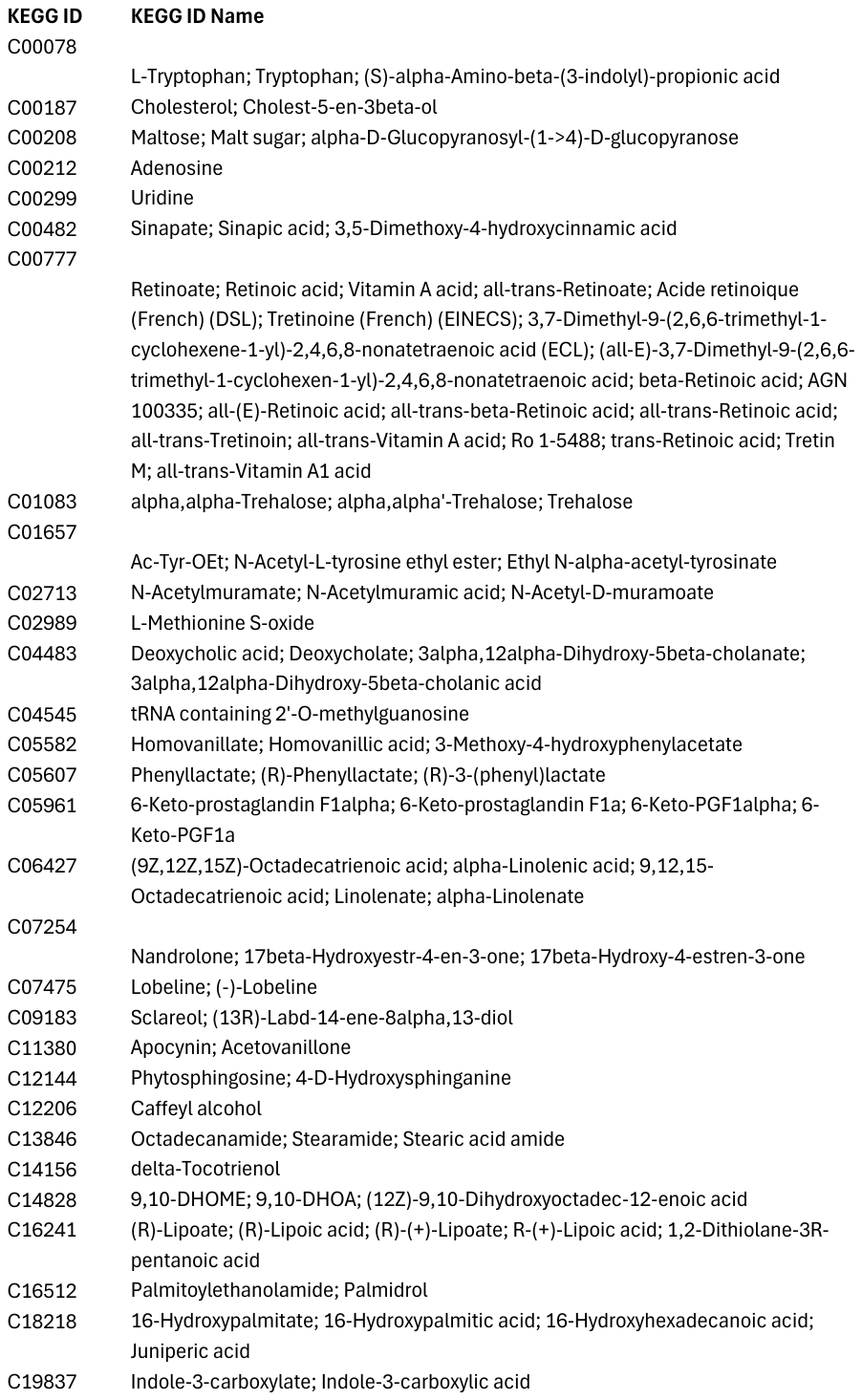}
    \label{tab:metabolites}
\end{table}

\begin{figure}
    \centering
    \spacingset{1}
    \includegraphics[width=0.9\linewidth]{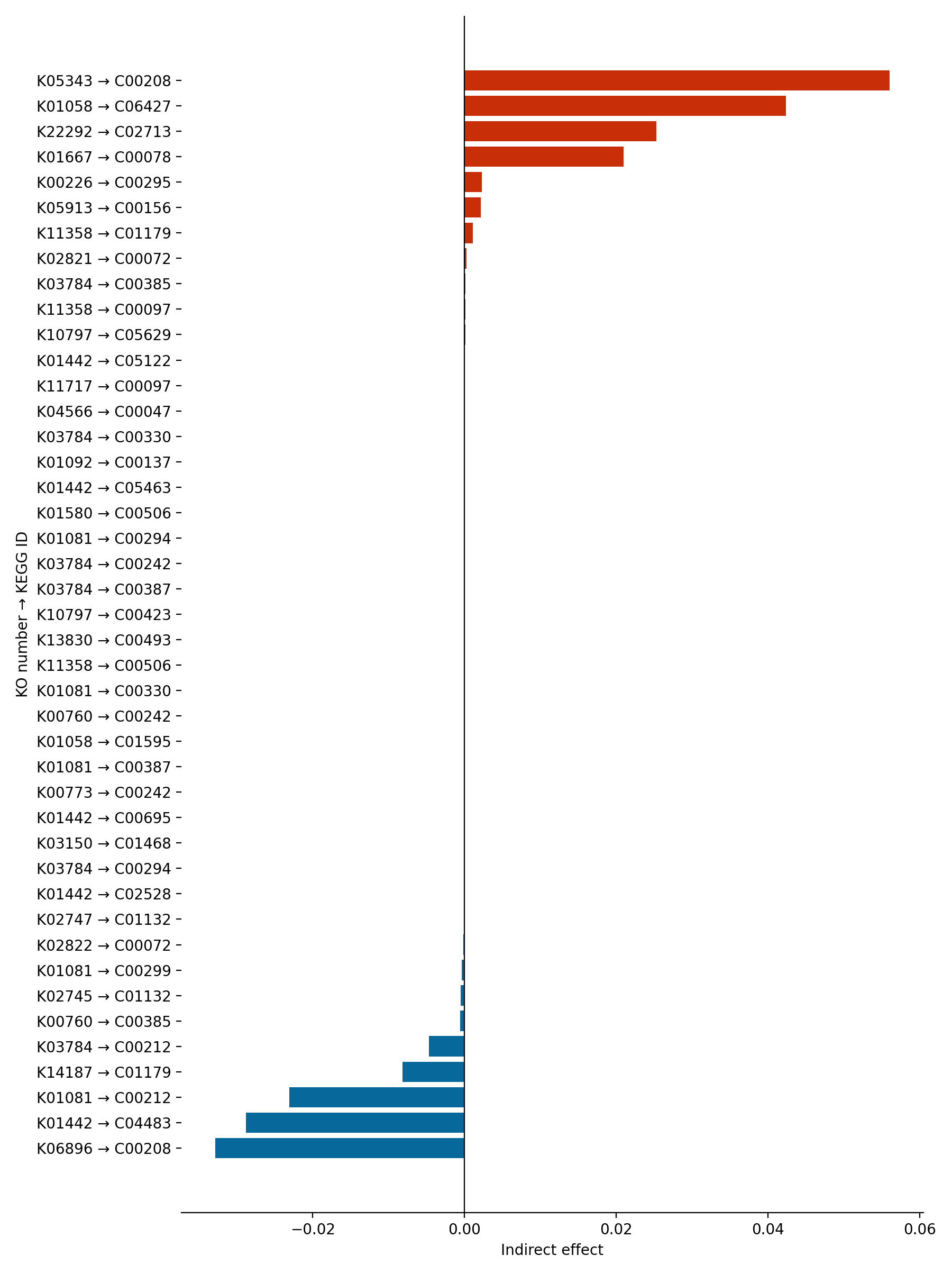}
    \caption*{Figure A1. Standardized indirect effects of KO gene groups through metabolites on body weight change. All variables were standardized, so each value reflects the change in outcome (in SD units) per one-SD increase in KO abundance, mediated through the paired metabolite.}
    \label{fig:ie_est}
\end{figure}

\begin{figure}
    \centering
    \spacingset{1}
    \includegraphics[width=\linewidth]{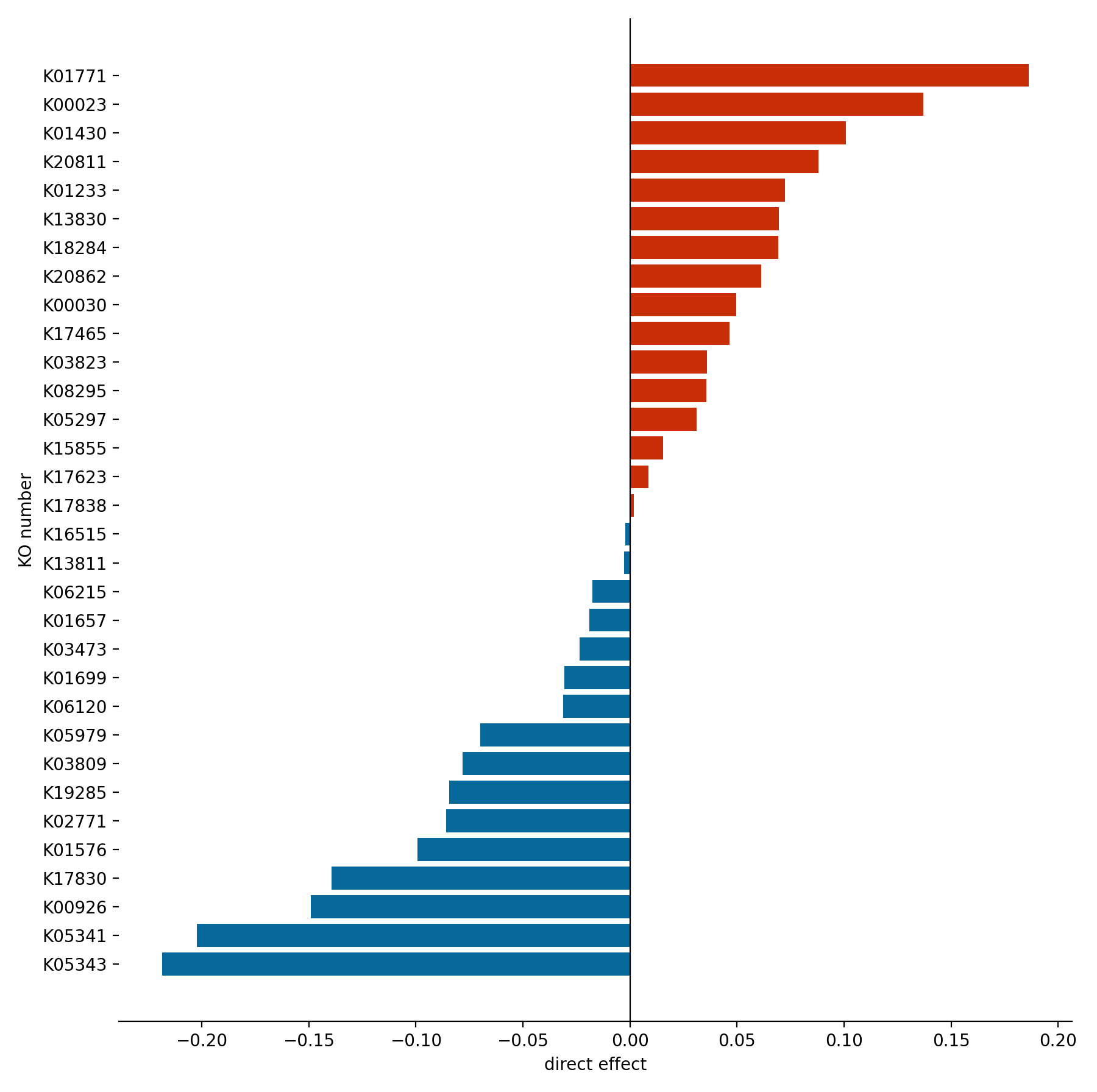}
    \caption*{Figure A2. Standardized direct effects of KO gene groups on body weight change. Each value reflects the change in outcome (in SD units) per one-SD increase in KO abundance.}
    \label{fig:de_est}
\end{figure}

\bibliographystyle{apalike}
\bibliography{reference}